\documentclass[12pt,draftcls,journal,onecolumn]{IEEEtran}
\usepackage{amsmath,amssymb,amsthm,mathtools,booktabs,cite}

\IfFileExists{needspace.sty}{\usepackage{needspace}}{\newcommand{\Needspace}[1]{\par}}
\usepackage{etoolbox}
\AtBeginEnvironment{lemma}{\Needspace{4\baselineskip}}
\AtBeginEnvironment{theorem}{\Needspace{8\baselineskip}}

\AtBeginEnvironment{proposition}{\Needspace{4\baselineskip}}
\AtBeginEnvironment{corollary}{\Needspace{4\baselineskip}}
\usepackage[hidelinks,bookmarksnumbered]{hyperref}
\hypersetup{pdftitle={Two Infinite Families of Cyclic Codes Supporting Nonisomorphic 4-Designs},
 pdfauthor={Shiyan Xiong},
 pdfsubject={Minimum-weight supports of cyclic codes on the projective line},
 pdfkeywords={cyclic codes, block designs, finite fields, MDS codes, projective line}}
\newtheorem{theorem}{Theorem}
\newtheorem{proposition}[theorem]{Proposition}
\newtheorem{lemma}[theorem]{Lemma}
\newtheorem{corollary}[theorem]{Corollary}

\newtheorem{remark}[theorem]{Remark}
\newtheorem{example}[theorem]{Example}
\newcommand{\F}{\mathbb F}
\newcommand{\C}{\mathcal C}
\newcommand{\D}{\mathcal D}
\newcommand{\A}{\mathcal A}
\newcommand{\R}{\mathcal R}
\newcommand{\W}{\mathcal W}
\newcommand{\V}{\mathcal V}
\newcommand{\s}{\sigma}
\newcommand{\ord}{\operatorname{ord}}
\newcommand{\PGL}{\mathrm{PGL}}
\newcommand{\PG}{\mathrm{PG}}
\newcommand{\G}{\mathrm{P}\Gamma\mathrm{L}}
\newcommand{\Tr}{\operatorname{Tr}}
\newcommand{\rank}{\operatorname{rank}}
\newcommand{\im}{\operatorname{im}}
\newcommand{\pair}[2]{\langle #1,#2\rangle_{\F_2}}
\newcommand{\secno}[1]{Section~\ref{#1}}
\newcommand{\lem}[1]{Lemma~\ref{#1}}
\newcommand{\propn}[1]{Proposition~\ref{#1}}
\newcommand{\thm}[1]{Theorem~\ref{#1}}
\allowdisplaybreaks[1]
\begin{document}
\title{Two Infinite Families of Cyclic Codes\\Supporting Nonisomorphic 4-Designs}
\author{Shiyan Xiong%
\thanks{Shiyan Xiong is with the Hubei Key Laboratory of Applied Mathematics, Faculty of Mathematics and Statistics, Hubei University, Wuhan 430062, China (E-mail: \href{mailto:xionshiyan@163.com}{xionshiyan@163.com}).}}
\maketitle
\begin{abstract}
Let $q=2^m$, where $m\ge5$ is odd, and let $\sigma=2^{(m+1)/2}$.
For $\tau\in\{4,\sigma\}$, we study the $q$-ary cyclic code of
length $q+1$ with defining set $\{0,\pm1,\pm(\tau-1),\pm\tau,
\pm(\tau+1)\}$. We prove that both codes have parameters
$[q+1,q-8,8]_q$ and that the supports of their minimum-weight
codewords form simple $4$-$(q+1,8,(q^2-10q+136)/24)$ designs
of strength exactly four. For each code we characterize the
blocks by three equations on the finite points of the projective
line. We determine the number of blocks through four prescribed
points by a cubic splitting criterion in the first case and
by comparing two quadratic forms over $\F_2$ in the second.
The two designs coincide for $m=5$ and are nonisomorphic for
every odd $m\ge7$. They have a common $4$-subdesign of index
$5(q-4)/4$. For $m\ge7$, deleting this subdesign gives two
nonisomorphic $4$-designs of index $(q-8)(q-32)/24$. We also
determine the minimum distances of the dual codes, which are
$q-9$ and $q-11$, respectively, for $m\ge7$.

\end{abstract}

\IEEEpeerreviewmaketitle
\clearpage

\section{Introduction}\label{sec:intro}

Let $\C$ be a linear code over $\F_q$. A standard way to construct
a combinatorial design from $\C$ is to take the coordinate positions
as points and the distinct supports of the codewords of a fixed
weight as blocks. The Assmus--Mattson theorem~\cite{AM} gives
sufficient conditions for these blocks to form a $t$-design in
terms of the weights of $\C$ and $\C^\perp$. A different approach
uses the action of an automorphism group on the coordinate positions.
For instance, Ding, Tang, and Tonchev~\cite{DTT} constructed cyclic
codes of length $q+1$ for which the supports of each nonzero weight
are invariant under the natural action of $\PGL(2,q)$. The sharp
$3$-transitivity of this action gives $3$-designs.

The construction of infinite families of linear codes supporting
$4$-designs is more difficult. Ding and Tang~\cite{DT20} obtained
infinite families of near-MDS codes supporting $2$-designs and
$3$-designs. Subsequently, Tang and Ding~\cite[Th.~37]{TD} proved
that, for $q=2^m$ with $m\ge5$ odd, the minimum-weight codewords
of the narrow-sense BCH code of length $q+1$ and designed distance
four support a
\[
                   4\text{-}\left(q+1,6,\frac{q-8}{2}\right)
\]
design. Yan and Zhou~\cite{YZ} studied the weight-seven codewords
of the same code and obtained further $4$-designs. More recently,
Baek and Kim~\cite[Ths.~1.1 and~1.2]{BK} constructed another family
of cyclic codes with the same parameters as the codes of Tang and
Ding. They showed that the two families of minimum-weight support
designs are nonisomorphic.

The starting point of this paper is the projective representation
of the two codes in Baek and Kim~\cite[Sec.~3 and Prop.~3.9]{BK}.
Let $\s=2^{(m+1)/2}$. For each $\tau\in\{4,\s\}$, the six parity
checks in that representation are obtained from polynomials of
the form $A(x)+x^\tau B(x)$, where $\deg A,\deg B\le2$.
We consider the nine checks obtained by allowing a quadratic
polynomial in $x^\tau$. More precisely, for polynomials $A,B,C$
of degree at most two over $\F_q$, we consider
\begin{equation}\label{eq:three}
              A(x)+x^\tau B(x)+x^{2\tau}C(x).
\end{equation}
We homogenize~\eqref{eq:three} to degree $2+2\tau$ and evaluate
on the projective line. A change of coordinates and nonzero column scalings give
two cyclic codes, denoted by $\C_4$ and $\C_\s$. Table~\ref{tab:prior}
compares their parameters with those of the two six-check codes.

\begin{table}[htbp]
\centering
\caption{Cyclic codes of length $q+1$ and their minimum-weight support designs
for odd $m\ge7$. Here $d$ and $d^\perp$ are the minimum distances of a code and its dual.}\label{tab:prior}
\smallskip
\small
\setlength{\tabcolsep}{6pt}
\renewcommand{\arraystretch}{1.24}
\begin{tabular}{@{}lcccc@{}}
\toprule
Construction & Dimension & $d$ & $d^\perp$ & $4$-design index\\
\midrule
Tang and Ding~\cite{TD} & $q-5$ & $6$ & $q-5$ & $(q-8)/2$\\
Baek and Kim~\cite{BK}  & $q-5$ & $6$ & $q-5$ & $(q-8)/2$\\
$\C_4$ (this paper)     & $q-8$ & $8$ & $q-9$ & $(q^2-10q+136)/24$\\
$\C_\s$ (this paper)    & $q-8$ & $8$ & $q-11$ & $(q^2-10q+136)/24$\\
\bottomrule
\end{tabular}
\end{table}

Our main result is that the minimum-weight codewords of both
$\C_4$ and $\C_\s$ support simple
\[
               4\text{-}\left(q+1,8,\frac{q^2-10q+136}{24}\right)
\]
designs for every odd $m\ge5$. The two designs have strength exactly
four. For $m=5$ they coincide with the design of
Bierbrauer~\cite[Th.~1]{Bier} on $33$ points. For every odd
$m\ge7$ they are nonisomorphic. In the projective labeling of
Baek and Kim~\cite[Prop.~4.3]{BK}, their two six-point designs
have no common block. The two eight-point designs considered here
contain a common $4$-design of index $5(q-4)/4$. Deleting this
common subdesign gives another pair of nonisomorphic $4$-designs
when $m\ge7$.

We briefly describe the main counting problem. By $3$-transitivity,
four given points can be written as $\{\infty,0,1,t\}$, where
$t\in\F_q\setminus\{0,1\}$. It remains to show that the number
of blocks through these four points is independent of $t$. For
each of the two codes we prove that a block determines a unique
point outside it. Sending this point to $\infty$ gives three
equations in the elementary symmetric functions for $\C_4$ and
three power-sum equations for $\C_\s$. For $\C_4$ we count the
solutions and use a cubic splitting criterion to remove pairs
of four-sets with a common point. For $\C_\s$ we reduce the count to the
number of arguments on which two quadratic forms over $\F_2$
agree. The two counts yield the same index.

The rest of the paper is organized as follows.
Section~\ref{sec:pre} recalls the results needed in the proofs.
Section~\ref{sec:projective} defines the two cyclic codes and
characterizes their supports of size eight. In \secno{sec:designs}
we prove \thm{th:main} by counting the blocks through a fixed
four-subset. Section~\ref{sec:comparison} compares the designs
and proves \thm{th:iso}. Section~\ref{sec:dual} determines the
dual minimum distances in \thm{th:dual}. Section~\ref{sec:examples}
gives examples, and \secno{sec:conclusion} concludes the paper.
The Appendix proves the existence of a codeword of weight $q-11$
in $\C_\s^\perp$ for every odd $m\ge7$.

\section{Preliminaries}\label{sec:pre}

Throughout this paper, $m\ge5$ is an odd integer, $q=2^m$,
$F=\F_q$, $K=\F_{q^2}$ and $\s=2^{(m+1)/2}$. The exponent $\tau$
will always be either $4$ or $\s$ unless otherwise specified.
We write $F^*=F\setminus\{0\}$ and denote the absolute trace
from $F$ to $\F_2$ by $\Tr$.

\subsection{Linear codes and support designs}

Let $\C$ be an $[n,k,d]_q$ linear code with parity-check matrix $H$.
For a codeword $\mathbf c=(c_i)_{i=0}^{n-1}$, its support and weight
are given by
\[
       \operatorname{supp}(\mathbf c)=\{i:c_i\ne0\},\qquad
       \operatorname{wt}(\mathbf c)=|\operatorname{supp}(\mathbf c)|.
\]
Let $A_w(\C)$ denote the number of codewords of weight $w$.
In forming a support design we count each distinct support once.
For a set $S$ of coordinates, let $H[S]$ denote the corresponding
submatrix of $H$.

\begin{lemma}\label{lem:column}
Suppose that every $w-1$ columns of $H$ are linearly independent.
A $w$-subset $S$ is the support of a codeword if and only if
$\rank H[S]=w-1$. In that case exactly $q-1$ codewords have
support $S$.
\end{lemma}
\begin{proof}
By the column criterion of Huffman and Pless~\cite[Th.~1.4.13
and Cor.~1.4.14]{HP}, a nonzero word supported in $S$ corresponds
to a nontrivial linear relation among the columns of $H[S]$.
The independence hypothesis implies $\rank H[S]\ge w-1$. If
a relation exists, equality holds and
$\dim_F\ker H[S]=w-(w-1)=1$. Every nonzero vector in this kernel
has all its entries nonzero, since a zero entry would give a
relation on at most $w-1$ columns. Extending the $q-1$ nonzero
vectors by zeros outside $S$ proves the assertion.
\end{proof}

A simple $t$-$(v,k,\lambda)$ design consists of a $v$-set of points
and a family of distinct $k$-subsets, called blocks, such that
every $t$-subset lies in exactly $\lambda$ blocks. The largest
such $t$ is its strength. We use the following two counting
identities from Huffman and Pless~\cite[Ths.~8.1.3 and~8.1.6]{HP}.
If there are $b$ blocks and $\lambda_i$ denotes the number
of blocks through a fixed $i$-subset for $0\le i\le t$, then
\begin{equation}\label{eq:incidence}
    b\binom{k}{t}=\lambda\binom{v}{t},\qquad
    (v-i)\lambda_{i+1}=(k-i)\lambda_i\quad (0\le i<t).
\end{equation}
For the first identity, count the incident pairs of a $t$-subset
and a block. For the second, fix $i$ points and count the choices
of a block containing them together with one more point in that
block. Starting with $\lambda_t=\lambda$, the second count proves
by downward induction that each $\lambda_i$ is independent of the
chosen $i$-subset.

Two codes are monomially equivalent if a permutation of the
coordinates followed by nonzero coordinate scalings takes one
code onto the other. Such a map sends the distinct supports of
weight $w$ of one code to those of the other by the same permutation.
In particular, nonisomorphic minimum-weight support designs imply
monomially inequivalent codes.

\subsection{Finite-field identities}

Since $\s^2=2^{m+1}=2q$, for $x\in F$ we have
\begin{equation}\label{eq:frob}
 x^{\s^2}=x^2,\qquad x^{\s^3}=x^{2\s},\qquad
        (\s-1)(\s+1)\equiv1\pmod{q-1}.
\end{equation}
Thus the $(\s-1)$st and $(\s+1)$st power maps are mutually
inverse on $F^*$. Since $m$ is odd, $q\equiv2\pmod3$.
It follows that $x\mapsto x^3$ also permutes $F^*$ and
$x^2+x+1$ has no root in $F$. In particular, for either choice
of $\tau$,
\begin{equation}\label{eq:fixed}
                    x^\tau=x\ \Longleftrightarrow\ x\in\F_2 .
\end{equation}
For $\tau=4$ a nonzero fixed point satisfies $x^3=1$ and
hence $x=1$. For $\tau=\s$ it follows by applying the $\s$th power
again and using~\eqref{eq:frob}.

We use the trace identities of Lidl and Niederreiter~\cite[Ths.~2.23--2.25
and Sec.~5.1]{LN} in the following form. For any binary subspace
$W\subseteq F$, its orthogonal complement in $F$ is
\[
 W^\perp=\{z\in F:\Tr(zw)=0\ \text{for all }w\in W\}.
\]

\begin{lemma}\label{lem:trace}
The map $\Tr$ is $\F_2$-linear, $\Tr(1)=1$, and
$\Tr(x^{2^j})=\Tr(x)$ for every $x\in F$ and $j\ge0$.
Each of the equations $z^2+z=a$ and $z^\s+z=a$ has two
solutions in $F$ if $\Tr(a)=0$ and no solution in $F$ otherwise.
For every binary subspace $W$ and $z\in F$,
\begin{equation}\label{eq:orth}
 |W^\perp|=\frac q{|W|},\qquad
 \sum_{w\in W}(-1)^{\Tr(zw)}=
 \begin{cases}
 |W|,&\text{if } z\in W^\perp,\\
 0,&\text{if } z\notin W^\perp .
 \end{cases}
\end{equation}
\end{lemma}
\begin{proof}
The trace formula $\Tr(x)=\sum_{i=0}^{m-1}x^{2^i}$ gives
linearity, Frobenius invariance and $\Tr(1)=1$ because $m$ is
odd. The identity $z^2+z=z(z+1)$ and~\eqref{eq:fixed} show
that both linear maps have kernel $\F_2$.
Both images lie in $\ker\Tr$ and have size $q/2=|\ker\Tr|$.
This proves the assertion about solutions. For $z\ne0$ we have
$\Tr(zz^{-1})=1$, so the trace pairing is nondegenerate. Thus
$\dim_{\F_2}W^\perp=m-\dim_{\F_2}W$. If $z\notin W^\perp$,
translation by a $w_0\in W$ with $\Tr(zw_0)=1$ changes the
sign of the sum in~\eqref{eq:orth}. Otherwise every term is one.
\end{proof}

\begin{lemma}[Moore determinant criterion]\label{lem:moorecriterion}
Let $1\le r\le m$ and $x_1,\ldots,x_r\in F$. Then
\begin{equation}\label{eq:moore}
  \det\bigl(x_i^{\s^j}\bigr)_{\substack{1\le i\le r\\0\le j<r}}\ne0
   \quad\Longleftrightarrow\quad
  x_1,\ldots,x_r\ \text{are linearly independent over }\F_2 .
\end{equation}
\end{lemma}
\begin{proof}
This is the fixed-field form of the Moore determinant criterion
in Guruswami, Xing, and Yuan~\cite[Lemma~3.3]{GXY}. We include
a proof for the automorphism used here. A binary relation among
the $x_i$ gives the same relation among the rows. Conversely,
suppose the $x_i$ are independent. Divide column $j$ by
$x_1^{\s^j}$ and put $z_i=x_i/x_1$. Starting at the last column,
add the preceding column to each column except the first.
The first row becomes $(1,0,\ldots,0)$. The remaining minor
is the Moore matrix on $z_i^\s+z_i$ for $2\le i\le r$.
A binary relation among these elements would give a binary
combination of $z_2,\ldots,z_r$ lying in $\F_2$ by~\eqref{eq:fixed}.
Since $1,z_2,\ldots,z_r$ are independent, all its coefficients
must be zero. Induction on $r$ proves~\eqref{eq:moore}.
\end{proof}

\subsection{Elementary symmetric functions and power sums}

For $S\subseteq F$ write $e_j(S)$ for the $j$th elementary
symmetric function of its elements and $p_j(S)=\sum_{x\in S}x^j$.
For $e_0(S)=1$, expansion in characteristic two gives
\begin{equation}\label{eq:roots}
 \prod_{x\in S}(X+x)=\sum_{j=0}^{|S|}e_j(S)X^{|S|-j}.
\end{equation}
By Newton's identities in Lidl and Niederreiter~\cite[Th.~1.75]{LN}, for $1\le j\le|S|$,
\begin{equation}\label{eq:newton}
                 j e_j(S)=\sum_{i=1}^j e_{j-i}(S)p_i(S).
\end{equation}
If $e_1(S)=0$, then $p_1(S)=p_2(S)=p_4(S)=0$ by squaring.
Taking $j=3,5$ in~\eqref{eq:newton}, for $|S|\ge5$ we obtain
\begin{equation}\label{eq:odd}
 e_3(S)=p_3(S),\qquad e_5(S)=p_5(S)+e_2(S)p_3(S).
\end{equation}

For a four-subset $A\subset F$, put $a=e_1(A)$, $b=e_2(A)$
and $c=e_3(A)$. Translating by $h$ replaces $X$ by $X+h$ in
$X^4+aX^3+bX^2+cX+e_4(A)$. In characteristic two,
$(X+h)^4=X^4+h^4$ and $(X+h)^3=X^3+hX^2+h^2X+h^3$.
Comparing the coefficients of $X^3,X^2,X$ in~\eqref{eq:roots}
therefore gives
\begin{equation}\label{eq:fourtrans}
 e_1(A+h)=a,\qquad e_2(A+h)=b+ah,\qquad e_3(A+h)=c+ah^2 .
\end{equation}

\section{Two cyclic codes and their supports of size eight}\label{sec:projective}

\subsection{The defining sets and dimensions}

Let $n=q+1$ and let $\beta\in K^*$ have multiplicative order $n$.
For $\tau\in\{4,\s\}$, define
\begin{align}
 T_\tau&=\{0,\pm1,\pm(\tau-1),\pm\tau,\pm(\tau+1)\}\pmod n,
                    \label{eq:T}\\
 \C_\tau&=\left\{(c_0,\ldots,c_{n-1})\in F^n:
      \sum_{j=0}^{n-1} c_j\beta^{ij}=0\
                    \text{for all }i\in T_\tau\right\}.\label{eq:C}
\end{align}
In particular, $T_4=\{0,\pm1,\pm3,\pm4,\pm5\}$. We denote the
set of distinct supports of weight eight in $\C_\tau$ by $\D_\tau$.

\begin{lemma}\label{lem:dimension}
The code $\C_\tau$ is a cyclic code of dimension $q-8$ with
generator polynomial
\begin{equation}\label{eq:gen}
 g_\tau(Z)=(Z-1)\prod_{i\in\{1,\tau-1,\tau,\tau+1\}}
               \bigl(Z^2+(\beta^i+\beta^{-i})Z+1\bigr).
\end{equation}
\end{lemma}
\begin{proof}
Since $q\equiv-1\pmod n$, the $q$-cyclotomic coset of $i$
modulo $n$ is $\{i,-i\}$ for each of the four positive exponents
in~\eqref{eq:T}. These cosets are pairwise disjoint because
$1<\tau-1<\tau<\tau+1<n/2$. The coset of zero is $\{0\}$.
By the defining-set description of cyclic codes in Huffman and
Pless~\cite[Th.~4.4.2]{HP}, the generator polynomial is
$\prod_{i\in T_\tau}(Z-\beta^i)$. Pairing the conjugate roots
$\beta^i$ and $\beta^{-i}$ gives~\eqref{eq:gen}. Their sums lie
in $F$ and the nine roots are distinct. It follows that
\begin{equation}\label{eq:dim}
        \dim_F\C_\tau=n-\deg g_\tau=(q+1)-(1+2\cdot4)=q-8 .
\end{equation}
\end{proof}

\subsection{A parity-check matrix on the projective line}

Write $P=\PG(1,q)=F\cup\{\infty\}$, using the representatives
$(x:1)$ for $x\in F$ and $(1:0)$ for $\infty$.
Let $H_\tau$ be the $9$ by $q+1$ matrix obtained by evaluating
the nine homogeneous monomials
\begin{equation}\label{eq:forms}
            X^{i+j\tau}Y^{2+2\tau-i-j\tau},\qquad 0\le i,j\le2,
\end{equation}
on these representatives. We order the rows by $j$ and then by $i$.
In particular, the column at a finite point $x$ and the column
at $\infty$ are
\begin{equation}\label{eq:columns}
 \begin{aligned}
 H_\tau(x)&=(1,x,x^2,x^\tau,x^{\tau+1},x^{\tau+2},
                   x^{2\tau},x^{2\tau+1},x^{2\tau+2})^{\mathsf T},\\
 H_\tau(\infty)&=(0,0,0,0,0,0,0,0,1)^{\mathsf T}.
 \end{aligned}
\end{equation}
The span of the forms in~\eqref{eq:forms} is denoted by $\V_\tau$.
Setting $Y=1$ gives exactly the polynomials in~\eqref{eq:three}.

The following argument uses the projective evaluation method of
Baek and Kim~\cite[Lemma~2.8 and Prop.~3.9]{BK}. Related
constructions using invariant spaces of homogeneous polynomials
and the change of coordinates to the unit circle are given by
Wang, Wu, and Hu~\cite[Props.~2, 4 and~5]{WWH}.

\begin{lemma}\label{lem:projective}
The matrix $H_\tau$ has rank nine over $F$, and $\ker_F H_\tau$
is monomially equivalent to $\C_\tau$. For any $S\subseteq P$,
the rank of $H_\tau[S]$ is unchanged when a member of
$\G(2,q)$ is applied to $S$.
\end{lemma}
\begin{proof}
The nine exponents in~\eqref{eq:columns} are distinct. Since
$2+2\tau<q$, a linear combination of the rows that is zero
on all $q$ finite points would give a polynomial of degree
less than $q$ with $q$ roots. All nine coefficients are therefore
zero.

To relate~\eqref{eq:columns} to~\eqref{eq:C}, note that each
monomial in~\eqref{eq:forms} is a product
\[
               (X^iY^{2-i})(X^jY^{2-j})^\tau .
\]
An invertible linear substitution sends each quadratic factor
to another quadratic form. Since the $\tau$th power is additive,
the transformed products belong to $\V_\tau$. Applying the
inverse substitution gives equality of the two spans. The same
argument holds over $K$.

Choose $\theta\in K\setminus F$ and set $L=X+\theta Y$ and
$\bar L=X+\theta^q Y$. On $P$, neither form is zero and
$L^q=\bar L$. Since $\theta^q\ne\theta$, the fractional linear
map $z=L/\bar L$ is injective. Moreover $z^q=z^{-1}$, so
$z$ takes its $q+1$ distinct values in the group
$\{u\in K^*:u^{q+1}=1\}=\langle\beta\rangle$.
Using $L,\bar L$ as the two variables in~\eqref{eq:forms}
amounts to an invertible row operation over $K$.
Divide the column at each point by the value of
$(L\bar L)^{1+\tau}\in F^*$. The entry in row $(i,j)$ becomes
\begin{equation}\label{eq:unit}
 \frac{L^{i+j\tau}\bar L^{2+2\tau-i-j\tau}}{(L\bar L)^{1+\tau}}
       =z^{i+j\tau-(1+\tau)}=z^{(i-1)+(j-1)\tau}.
\end{equation}
As $i,j$ range from zero to two, the exponents on the right
of~\eqref{eq:unit} give precisely $T_\tau$. Ordering the columns
by $z=\beta^k$ gives~\eqref{eq:C}. Although the change of rows
was made over $K$, it does not change the set of solutions in
$F^n$. The column scalings belong to $F^*$. This proves the
monomial equivalence. We use this same labeling of $P$ for
both $\D_4$ and $\D_\s$.

For the last assertion, let $g(x)=(ax+b)/(cx+d)$ with
$ad-bc\ne0$. The substitution $(X,Y)\mapsto(aX+bY,cX+dY)$
induces an invertible matrix $M$ on the nine forms. For finite
$x$ with $cx+d\ne0$, homogeneity gives
\begin{equation}\label{eq:action}
       M H_\tau(x)=(cx+d)^{2+2\tau} H_\tau(g(x)).
\end{equation}
The same statement with a nonzero scalar holds at the other
points by using their homogeneous representatives. Therefore
$\rank H_\tau[g(S)]=\rank H_\tau[S]$. A field automorphism
applies the same automorphism to every entry in~\eqref{eq:columns},
preserving the rank. These transformations generate $\G(2,q)$.
\end{proof}

\subsection{A lower bound on the minimum distance}

\begin{lemma}\label{lem:seven}
Any seven columns of $H_\tau$ are linearly independent. In particular,
$d(\C_\tau)\ge8$. For every eight-subset $S$ of $P$,
\begin{equation}\label{eq:dependent}
       S\in\D_\tau\quad\Longleftrightarrow\quad
       \rank H_\tau[S]=7 .
\end{equation}
Every such support belongs to exactly $q-1$ codewords of weight eight.
\end{lemma}
\begin{proof}
For $x\in F$ put $v_\tau(x)=(1,x,x^\tau,x^{1+\tau})^{\mathsf T}$
and $v_\tau(\infty)=(0,0,0,1)^{\mathsf T}$.
These vectors represent the $(q+1)$-arc in $\PG(3,q)$ studied by
Ceria and Pavese~\cite{CP}. Their hypothesis on the exponent
holds since $\gcd(2,m)=\gcd((m+1)/2,m)=1$. To see the required
independence directly, repeat the argument for~\eqref{eq:action}
with linear forms in place of quadratics. By sharp $3$-transitivity
we may take four given points to $\infty,0,1,t$, where $t\ne0,1$.
The corresponding determinant is
\[
 \begin{vmatrix}
     0&1&1&1\\
     0&0&1&t\\
     0&0&1&t^\tau\\
     1&0&1&t^{1+\tau}
 \end{vmatrix}
       =t^\tau+t\ne0
\]
by~\eqref{eq:fixed}. Thus any four of the vectors are independent.

Now fix seven points. Choose one of them, say $x_0$, and partition
the other six into two triples. For each triple choose a nonzero
linear form on $F^4$ that is zero on its three vectors. Denote
the two forms by $L_1,L_2$. Neither can be zero at $v_\tau(x_0)$,
since four vectors are independent. The products of two entries of
$v_\tau(x)$ are exactly the entries of~\eqref{eq:columns}, allowing
repetitions. Consequently
\[
                  L_1(v_\tau(x))L_2(v_\tau(x))
\]
is a linear combination of the nine rows of $H_\tau$. Restricted
to the seven points, it is nonzero only at $x_0$. Choosing each
point in turn gives seven independent restricted rows in the row
space, as required. Lemmas~\ref{lem:column} and~\ref{lem:projective}
now give~\eqref{eq:dependent} and the support multiplicity.
\end{proof}

\begin{remark}\label{rem:mds}
Let $V_\tau$ be the matrix with columns $v_\tau(x)$. Its row space
is an $[q+1,4,q-2]_q$ MDS code, since any four columns are
independent. In the terminology of Randriambololona~\cite{Schur},
the row space of $H_\tau$ is the Schur square of this MDS code.
Indeed, it is generated by the coordinatewise products of pairs
of rows of $V_\tau$. In particular, a relation with coefficients
$w_x$ on the eight columns indexed by $S$ is equivalent to
\[
          V_\tau[S]\operatorname{diag}(w_x:x\in S)
                                   V_\tau[S]^{\mathsf T}=0 .
\]
By \lem{lem:seven} every $w_x$ in a nonzero relation is nonzero.
Multiplying column $x$ by $\sqrt{w_x}$ therefore gives a
self-orthogonal $[8,4,5]_q$ MDS code. Its dimension is half its
length, so it is self-dual. Conversely, squaring the multipliers
of any such scaling gives a relation and hence a block by
\eqref{eq:dependent}.
\end{remark}

\subsection{A criterion for the supports of size eight in \texorpdfstring{$\C_4$}{the first code}}\label{sec:criteria}

The rank test~\eqref{eq:dependent} involves nine rows. For each of
the two codes, we now reduce that test to three equations on finite
points. We shall first choose one point $p$ outside the given set
and send $p$ to $\infty$. Two projective transformations with this
property differ by an affine transformation of the image, since the
stabilizer of $\infty$ in $\PGL(2,q)$ consists of the maps
$x\mapsto ax+b$ with $a\ne0$. The uniqueness of $p$ in the two
lemmas below is essential to the count in \secno{sec:designs}.
We call $p$ the \emph{distinguished point} of a block for the code
under consideration.

For $S\subseteq P$, let $P_S(X,Y)$ be the product of the linear
forms $X+xY$ for $x\in S\cap F$, with the additional factor $Y$
if $\infty\in S$. In particular, $P_S$ has only simple roots.
When $S\subseteq F$, setting $Y=1$ gives~\eqref{eq:roots}.

\begin{lemma}\label{lem:point4}
An eight-subset $S$ of $P$ belongs to $\D_4$ if and only if there
is a point $p\notin S$ such that, after sending $p$ to $\infty$,
the image $S'$ satisfies
\begin{equation}\label{eq:aff4}
                e_1(S')=e_2(S')=e_3(S')=0.
\end{equation}
For each $S\in\D_4$, this point is unique.
\end{lemma}
\begin{proof}
For $\tau=4$, the nine exponents of $X$ in~\eqref{eq:forms} are
$0,1,2,4,5,6,8,9,10$. Thus a homogeneous form of degree ten
belongs to $\V_4$ if and only if the coefficients of $X^3Y^7$
and $X^7Y^3$ are zero. Write
\[
                P_S(X,Y)=\sum_{i=0}^8 a_i X^iY^{8-i}.
\]
A form of degree ten that is zero at every point of $S$ is
divisible by all eight distinct linear factors of $P_S$. It is
therefore the product of $P_S$ and a quadratic of the form
$uY^2+vXY+wX^2$. The two coefficients to be set equal to zero
are $a_3u+a_2v+a_1w$ and $a_7u+a_6v+a_5w$. Consequently
\begin{equation}\label{eq:matrix4}
 M_S=\begin{pmatrix}a_3&a_2&a_1\\a_7&a_6&a_5\end{pmatrix},
 \qquad 9-\rank H_4[S]=3-\rank M_S .
\end{equation}
Indeed, the two sides of the dimension equality count the dimension
of the same space, first by taking the kernel of evaluation on
$\V_4$, and then by taking the kernel on the three quadratic
coefficients. Multiplication by the nonzero form $P_S$ is injective.
Combining~\eqref{eq:matrix4} with~\eqref{eq:dependent} yields
\begin{equation}\label{eq:rankone}
                   S\in\D_4\quad\Longleftrightarrow\quad
                   \rank M_S=1 .
\end{equation}

Suppose that $S\in\D_4$. Since fourth powers permute $F$, we may
write the rank-one matrix in~\eqref{eq:matrix4} as
\[
       M_S=\begin{pmatrix}u^4\\v^4\end{pmatrix}
                   \begin{pmatrix}b_3&b_2&b_1\end{pmatrix}.
\]
Regrouping the coefficients of $P_S$ using this factorization gives
\begin{equation}\label{eq:quarticfact}
 \begin{aligned}
 P_S
 &=a_0Y^8+a_4X^4Y^4+a_8X^8\\
 &\quad +(uY+vX)^4(b_3X^3Y+b_2X^2Y^2+b_1XY^3).
 \end{aligned}
\end{equation}
The first three terms in~\eqref{eq:quarticfact} are the fourth
power of a quadratic. The column space of $M_S$ determines
$(u^4,v^4)$ up to a nonzero scalar and therefore determines the
linear factor $uY+vX$ up to a nonzero scalar.

This factor determines a point independently of coordinates.
Indeed, after an invertible substitution the first term remains
a fourth power of a quadratic. In the last term, any pure fourth
powers of $X$ or $Y$ in the transformed quartic can be absorbed
into the first term, since their products with the fourth power
of the transformed linear factor are themselves fourth powers.
The remaining three monomials give a factorization of the form
\eqref{eq:quarticfact}. The new matrix cannot have rank zero,
as then the transformed $P_S$ would itself be a fourth power,
contrary to its eight simple roots. Thus the zero of $uY+vX$
is carried to the corresponding point in the new coordinates.

Send that point to $\infty$. The transformed linear factor is
proportional to $Y$. If $\infty$ belonged to $S'$, the coefficient
of $X^8$ would be zero, and~\eqref{eq:quarticfact} would imply
$Y^4\mid P_{S'}$, contradicting simplicity. Hence $S'\subset F$.
The coefficients of $X^7Y,X^6Y^2,X^5Y^3$ are now zero. By
\eqref{eq:roots} they are $e_1(S'),e_2(S'),e_3(S')$, respectively.

Conversely, \eqref{eq:aff4} makes the second row of $M_{S'}$ zero.
The first row is nonzero by the same fourth-power argument. Thus
\eqref{eq:rankone} and \lem{lem:projective} give $S\in\D_4$.
The column space in this case is spanned by $(1,0)^{\mathsf T}$,
so the selected factor is $Y$. Pulling it back proves uniqueness.
\end{proof}

\subsection{A criterion for the supports of size eight in \texorpdfstring{$\C_\s$}{the second code}}

\begin{lemma}\label{lem:pointS}
An eight-subset $S$ of $P$ belongs to $\D_\s$ if and only if there
is a point $p\notin S$ such that, after sending $p$ to $\infty$,
the image $S'$ satisfies
\begin{equation}\label{eq:affS}
             p_1(S')=p_{1+\s}(S')=p_{1+2\s}(S')=0.
\end{equation}
For each $S\in\D_\s$, this point is unique.
\end{lemma}
\begin{proof}
By \lem{lem:projective} we may first choose coordinates in which
$S=\{x_1,\ldots,x_8\}\subset F$, since $|P|>8$. We determine
the coefficients of a column relation and then choose new
coordinates in which they are all one.

\smallskip\noindent\emph{Step 1. The rank of six rows.}
Consider the rows of~\eqref{eq:forms} with $i=0,2$ and $0\le j\le2$.
Writing $y=x^\s$ and using $x^2=y^\s$ from~\eqref{eq:frob}, their
entries are the values of
\[
                     1,\ y,\ y^2,\ y^\s,\ y^{1+\s},\ y^{2+\s}.
\]
A nonzero linear combination has the form $A(y)+y^\s B(y)$ with
$\deg A,\deg B\le2$. By Baek and Kim~\cite[Lemma~3.3(2)]{BK}
it has at most six distinct roots in $F$. Thus it cannot be zero
at all eight distinct values $x_i^\s$, and the six rows have rank
six. Their common kernel in $F^8$ has dimension $8-6=2$.

\smallskip\noindent\emph{Step 2. The coefficients of a dependence.}
If $S\in\D_\s$, let $(w_1,\ldots,w_8)$ be a nonzero column
relation. Each $w_i$ is nonzero by \lem{lem:seven}. By
\eqref{eq:columns} and~\eqref{eq:frob}, for $0\le i,j\le2$,
\begin{equation}\label{eq:powerrel}
 \sum_{k=1}^8 w_kx_k^{i+j\s}=0
 \quad\Longrightarrow\quad
 \sum_{k=1}^8 w_k^\s x_k^{i\s+2j}=0 .
\end{equation}
On the right of~\eqref{eq:powerrel}, taking $j=0,1$ supplies the six
equations of Step~1 for $(w_k^\s)_k$. Taking $j=1,2$ supplies
the same equations for $(x_k^2w_k^\s)_k$. The two vectors are
independent because their coordinatewise ratios $x_k^2$ are
distinct. They form a basis for the kernel in Step~1, which
also contains $(w_k)_k$. As all elements of $F$ have a unique
square root, the two coefficients of this linear combination
may be written as $d^2$ and $c^2$, respectively. Hence
\begin{equation}\label{eq:weights}
 \begin{aligned}
 w_k&=(cx_k+d)^2w_k^\s,\\
 w_k^{\s-1}&=(cx_k+d)^{-2},\\
 w_k&=(cx_k+d)^{-2(1+\s)} .
 \end{aligned}
\end{equation}
The first equality implies $cx_k+d\ne0$. The last follows by
raising the second to the power $1+\s$ and applying~\eqref{eq:frob}.

\smallskip\noindent\emph{Step 3. Reduction to three power sums.}
Choose $a,b\in F$ such that $ad-bc\ne0$, and let
$g(x)=(ax+b)/(cx+d)$. By~\eqref{eq:action} and~\eqref{eq:weights},
\[
  0=M\sum_{k=1}^8 w_kH_\s(x_k)
   =\sum_{k=1}^8 w_k(cx_k+d)^{2+2\s}H_\s(g(x_k))
   =\sum_{k=1}^8 H_\s(g(x_k)).
\]
Thus $p=g^{-1}(\infty)$ is outside $S$ and $S'=g(S)$ is finite.
The constant row sums to zero since $|S'|=8$. Of the remaining
eight rows in~\eqref{eq:columns}, five follow from the other three.
Indeed, suppressing $S'$ in the power sums, we have
\begin{equation}\label{eq:fivesums}
 p_2=p_1^2,\quad p_\s=p_1^\s,\quad p_{2\s}=p_1^{2\s},\quad
 p_{2+\s}=p_{1+\s}^\s,\quad p_{2+2\s}=p_{1+\s}^2 .
\end{equation}
Here the fourth identity uses $x^{\s^2}=x^2$. Hence the sum of
the columns is zero if and only if~\eqref{eq:affS} holds.

Conversely, \eqref{eq:affS} and~\eqref{eq:fivesums} give the
all-one relation on $S'$. By~\eqref{eq:action} it pulls back to
a relation of the form~\eqref{eq:weights} on $S$. By
\lem{lem:seven}, any two such relations are proportional.
Since $\gcd(2+2\s,q-1)=1$, their denominators must be proportional
on the eight points. Two linear polynomials proportional at two
distinct points with the same proportionality constant are
proportional as polynomials. Their homogenizations therefore have
the same zero in $P$. This proves uniqueness, including $c=0$.
\end{proof}

\subsection{Relation to earlier constructions on the finite points}\label{sec:related}

Equations~\eqref{eq:aff4} and~\eqref{eq:affS} also arise in codes
of length $q$ when the distinguished point is fixed at $\infty$.
We record these connections to specify which support families
occur before we take projective images.

For \eqref{eq:aff4}, denote the Teichm\"uller lift of $x\in F$
to the Galois ring $\operatorname{GR}(4,m)$ by $[x]$. For a zero-one
vector supported on an eight-set $S\subset F$, the first Goethals
check in Helleseth, Rong, and Yang~\cite[eq.~(1)]{HRY} holds
because $8=0$ in $\mathbb Z_4$. The other two checks become
\[
              \sum_{x\in S}[x]=0,\qquad 2\sum_{x\in S}[x]^3=0 .
\]
By the binary reduction in Helleseth, Rong, and Yang~\cite[Lemma~2]{HRY},
the first equality is equivalent to $e_1(S)=e_2(S)=0$.
The second is equivalent to $p_3(S)=0$ by reduction modulo two.
By~\eqref{eq:odd}, these are exactly the three equations in
\eqref{eq:aff4}. This argument applies only to zero-one vectors
in the quaternary code.

For \eqref{eq:affS}, let $B$ be the binary cyclic code of length
$q-1$ whose defining set is the union of the binary cyclotomic
cosets of $1,1+\s,1+2\s$ modulo $q-1$. Index the coordinates
by the powers of a primitive element of $F$ and add a parity
coordinate at zero. For a binary word supported on $S$, each
check at exponent $i$ now reads $\sum_{x\in S} x^i=0$, since
the added coordinate contributes $0^i=0$ for $i>0$. The parity
check is automatic for an eight-set. The membership of this word in the
extended code is therefore equivalent to~\eqref{eq:affS}.

We identify this code with one studied by Ding~\cite{Ding}.
Multiplication by two modulo $2^m-1$ rotates the $m$ binary
digits. The last two exponents have two ones at cyclic distances
$(m-1)/2$ and $(m-3)/2$, respectively. Their cosets are distinct,
and each has size $m$ because no nonidentity rotation of odd order
can interchange two ones. The coset of $1$ also has size $m$.
By Huffman and Pless~\cite[Ths.~4.4.2 and~4.4.9(iv)]{HP},
$B^\perp$ has dimension $3m$, and the only exponents outside its
defining set belong to the negatives of these three cosets.

Negation modulo $2^m-1$ complements the $m$ bits of each nonzero
residue. To find the smallest negative representative, place one
of the original ones in the most significant position and the other,
if present, as far to the left as the cyclic distance allows.
The smallest representatives in the three omitted cosets are thus
\[
       2^{m-1}-1,\qquad 2^{m-1}-1-\s/2,\qquad
       \delta=2^{m-1}-1-\s.
\]
In particular, $0,1,\ldots,\delta-2$ belong to the defining set
of $B^\perp$. It is contained in the binary BCH code with starting
exponent zero and designed distance $\delta$. By
Ding~\cite[Th.~9]{Ding}, that code also has dimension $3m$, so
the two codes coincide. Ding~\cite[Th.~8 and Example~6]{Ding}
proved that the weight-eight supports of the extended dual of
this BCH code form a
\[
                 3\text{-}\left(q,8,\frac{q^2-10q+136}{120}\right).
\]
This counts triples on $F$ for a fixed distinguished point.
For a $4$-design on $P$ we must count the blocks through an arbitrary
four-subset as the distinguished point varies.

\section{The 4-designs supported by the two cyclic codes}\label{sec:designs}

\subsection{Counting the blocks through four prescribed points}\label{sec:four}

Fix a four-subset $T$ of $P$. The sharp $3$-transitivity of
$\PGL(2,q)$ and \lem{lem:projective} allow us to assume that
$T=\{\infty,0,1,t\}$ with $t\in F\setminus\{0,1\}$.
For each possible distinguished point $y\in P\setminus T$,
the map $x\mapsto1/(x+y)$ takes $y$ to $\infty$ and $T$ to the
four-set $A_y$ given below. The sum of the elements of $A_y$ is
denoted by $a_y$. Thus
\begin{equation}\label{eq:A}
 \begin{aligned}
 A_y&=\left\{0,\frac1y,\frac1{y+1},\frac1{y+t}\right\},\\
 a_y&=\frac{(y+1)(y+t)+y(y+t)+y(y+1)}{y(y+1)(y+t)}
     =\frac{y^2+t}{D_y},\qquad D_y=y(y+1)(y+t).
 \end{aligned}
\end{equation}
By Lemmas~\ref{lem:point4} and~\ref{lem:pointS}, for a given
$y$ we must count the four-subsets $B$ of $F$ disjoint from
$A_y$ for which $A_y\cup B$ satisfies~\eqref{eq:aff4} or
\eqref{eq:affS}, respectively. We call such a $B$ a completion.
Each completion gives one block through $T$ by applying the
inverse map. Conversely, each block through $T$ determines one
$y$ and its four remaining points determine one completion.
This is why we can sum the counts over $y$ without dividing
by a multiplicity.

Both criteria require $p_1(B)=a_y$. The denominator in~\eqref{eq:A}
is nonzero, so $a_y=0$ for exactly one choice $y=\sqrt t$.
Indeed, $\sqrt t$ cannot be $0,1$ or $t$, as $t\ne0,1$.
For the remaining $(q-3)-1=q-4$ choices we divide all coordinates
by $a_y$. This preserves both criteria, since
$e_i(cS)=c^i e_i(S)$ and $p_i(cS)=c^i p_i(S)$. We then have
$A=a_y^{-1}A_y$ and seek a disjoint four-set $B$ with
$p_1(B)=p_1(A)=1$.

\subsection{Translation classes of four-sets of sum one}

For a four-set $A$ of sum one, there are three ways to divide
$A$ into two unordered pairs. In each division, multiply the
sum of the first pair by the sum of the second. Denote the set
of these three products by $R(A)$. Each pair sum is unchanged
by a translation in characteristic two, so $R(A+h)=R(A)$ for
all $h\in F$. We now show that the three products determine
$A$ up to translation.

\begin{lemma}\label{lem:translation}
The map $A\mapsto R(A)$ is a bijection from the translation
classes of four-sets of sum one onto the sets of nonzero
elements of two-dimensional binary subspaces of $\ker\Tr$.
\end{lemma}
\begin{proof}
Translate one element of $A$ to zero. Since $4h=0$, translation
preserves the sum. Write $A=\{0,d_1,d_2,d_3\}$ with
$d_1+d_2+d_3=1$. For each $i=1,2,3$, the sum of the two points
outside $\{0,d_i\}$ is $1+d_i$. Thus
\begin{equation}\label{eq:pairprod}
      R(A)=\{r_1,r_2,r_3\},\qquad r_i=d_i(1+d_i)=d_i^2+d_i .
\end{equation}
By \lem{lem:trace}, $\Tr(r_i)=0$. Moreover
$\sum_i r_i=(\sum_i d_i)^2+\sum_i d_i=0$. None of the $r_i$
is zero. In fact, $d_i=0$ is excluded and $d_i=1$ would force
the other two points to be equal. Two equal products would
force the third to be zero. Hence the products are the nonzero
elements of $\pair{r_1}{r_2}\subseteq\ker\Tr$.

Conversely, let $r_1,r_2,r_3$ be the three nonzero elements
of such a subspace. By \lem{lem:trace}, each of the three
equations in~\eqref{eq:pairprod} has two solutions differing
by one. Since $r_1+r_2+r_3=0$, their preimages satisfy
\[
              (d_1+d_2+d_3)^2+(d_1+d_2+d_3)=0 .
\]
The sum is therefore zero or one. Changing the first root by
one interchanges these two cases, so exactly four of the eight
choices give sum one. They all give the same translation class.
For example, adding one to $d_2,d_3$ gives
\[
 \{0,d_1,1+d_2,1+d_3\}=\{0,d_1,d_2,d_3\}+d_1 .
\]
The other two possibilities follow by translating by $d_2$ or
$d_3$. Thus the given products specify exactly one class.
\end{proof}

\subsection{The factors arising from the choice of the distinguished point}

For $r,s\in F$ define
\begin{equation}\label{eq:Ns}
           N_4(r,s)=r^2+rs+s^2,\qquad
           N_\s(r,s)=[r,s]=rs^\s+r^\s s.
\end{equation}
For either $\tau$, interchanging $r,s$ or replacing $s$ by $s+r$
leaves $N_\tau$ unchanged. These two operations generate all
six ordered bases of $W=\pair{r}{s}$ when $r,s$ are independent
over $\F_2$. Hence $N_\tau(W)$ is well defined. It is nonzero,
since
\[
 N_4(r,s)=r^2\bigl(1+s/r+(s/r)^2\bigr),\qquad
 N_\s(r,s)=r^{1+\s}\bigl((s/r)^\s+s/r\bigr),
\]
and $s/r\notin\{0,1\}$. Here we used~\eqref{eq:fixed} and the
absence of roots of $X^2+X+1$ in $F$.

Write $\W_\tau$ for the family of two-dimensional binary subspaces
$W\subseteq F$ with $N_\tau(W)=1$, and set $W^\times=W\setminus\{0\}$.
For a nonzero scalar $k$, it follows from~\eqref{eq:Ns} that
\begin{equation}\label{eq:scaling}
       N_4(kW)=k^2N_4(W),\qquad
       N_\s(kW)=k^{1+\s}N_\s(W).
\end{equation}
Both scalar power maps in~\eqref{eq:scaling} permute $F^*$ by
\eqref{eq:frob}. This allows the same counting argument to be
used for the two exponents.

\begin{lemma}\label{lem:normalize}
For each $\tau\in\{4,\s\}$ the following statements hold.
\begin{list}{\textup{(\roman{enumi})}}{%
\usecounter{enumi}\setlength{\leftmargin}{2em}%
\setlength{\itemsep}{3pt}\setlength{\topsep}{4pt}}
\item The family $\W_\tau$ has $(q-2)/6$ members. Two distinct
members intersect only in zero.
\item Each translation class in \lem{lem:translation} is specified
uniquely by $R(A)=kW^\times$ with $W\in\W_\tau$ and
$k\in W^\perp\setminus\{0\}$.
\item For fixed $t$ in~\eqref{eq:A}, let $\ell$ be the unique
nonzero scalar for which $W_0=\pair{1/\ell}{t/\ell}\in\W_\tau$.
For $a_y\ne0$ we have
\begin{equation}\label{eq:k}
 R(a_y^{-1}A_y)=kW_0^\times,\qquad
             k=\frac{\ell D_y}{(y^2+t)^2}.
\end{equation}
Each nonzero $k\in W_0^\perp$ occurs for exactly four choices of $y$.
\end{list}
\end{lemma}
\begin{proof}
(i) For every ratio $s/r\in F\setminus\{0,1\}$,
\eqref{eq:scaling} determines a unique ordered basis $(r,s)$
with $N_\tau(r,s)=1$. Dividing the $q-2$ ordered bases by the
$(4-1)(4-2)=6$ bases per plane gives the first count. If a
nonzero $r$ belongs to two members, the corresponding second
basis vectors $s,s'$ satisfy $N_\tau(r,s)=N_\tau(r,s')=1$.
For $\tau=4$, addition gives $(s+s')(s+s'+r)=0$. For $\tau=\s$,
it gives $[r,s+s']=0$, so $(s+s')/r\in\F_2$ by~\eqref{eq:fixed}.
In both cases $s'=s$ or $s'=s+r$, proving that the planes coincide.

(ii) By \lem{lem:translation}, $R(A)\cup\{0\}$ is a binary plane.
By~\eqref{eq:scaling} it is uniquely of the form $kW$ with
$W\in\W_\tau$. Its inclusion in $\ker\Tr$ is equivalent to
$\Tr(kw)=0$ for every $w\in W$, which is precisely $k\in W^\perp$.

(iii) By~\eqref{eq:A} the products corresponding to the three
possible partners of zero in $A_y$ are
\begin{align*}
 \frac1y\left(\frac1{y+1}+\frac1{y+t}\right)&=\frac{1+t}{D_y},\\
 \frac1{y+1}\left(\frac1y+\frac1{y+t}\right)&=\frac{t}{D_y},\\
 \frac1{y+t}\left(\frac1y+\frac1{y+1}\right)&=\frac{1}{D_y}.
\end{align*}
Scaling the four points by $a_y^{-1}$ multiplies each product
by $a_y^{-2}$. Using $a_y=(y^2+t)/D_y$ from~\eqref{eq:A} yields
\[
     R(a_y^{-1}A_y)=\frac{D_y}{(y^2+t)^2}\{1,t,1+t\}
                   =\frac{\ell D_y}{(y^2+t)^2} W_0^\times ,
\]
as claimed. For a fixed $k\ne0$, equation~\eqref{eq:k} becomes
\[
                 k(y^2+t)^2=\ell y(y+1)(y+t).
\]
This equation has degree four in $y$, so each $k$ occurs at most
four times. By (ii) and~\eqref{eq:orth}, the number of possible
nonzero values is at most $|W_0^\perp|-1=q/4-1$. There are
$q-4=4(q/4-1)$ admissible choices of $y$. Equality is therefore
necessary for each $k\in W_0^\perp\setminus\{0\}$.
\end{proof}

\subsection{The support design of \texorpdfstring{$\C_4$}{the first code}}\label{sec:quartic}

Let $T$ be a prescribed four-subset of $P$. By \lem{lem:point4},
it suffices to count the completions of the four-sets in~\eqref{eq:A}
subject to~\eqref{eq:aff4}. We first impose the three coefficient
conditions in~\eqref{eq:aff4} without requiring disjointness. We
then count and remove the pairs with a common point.

\Needspace{9\baselineskip}
\subsubsection{The coefficient conditions}

Let $A$ be the image of $T$ in the chosen affine coordinates, and put
$a=e_1(A)$, $b=e_2(A)$ and $c=e_3(A)$. For a four-set $B\subset F$,
the coefficients of $X^7,X^6,X^5$ in
$P_A(X,1)P_B(X,1)$ are, respectively,
\[
   a+e_1(B),\qquad b+ae_1(B)+e_2(B),\qquad
   c+be_1(B)+ae_2(B)+e_3(B).
\]
Setting these coefficients equal to zero gives $e_1(B)=a$ and
$e_2(B)=b+a^2$. Substitution into the third coefficient gives
$e_3(B)=c+ba+a(b+a^2)=c+a^3$. Thus the required equations are
\begin{equation}\label{eq:comp}
            e_1(B)=a,\qquad e_2(B)=b+a^2,\qquad e_3(B)=c+a^3 .
\end{equation}
We call any four-set $B$ satisfying~\eqref{eq:comp} a candidate.
If $A\cap B=\varnothing$, then $P_A(X,1)P_B(X,1)=P_{A\cup B}(X,1)$,
so~\eqref{eq:comp} is equivalent to~\eqref{eq:aff4} for $A\cup B$.

\smallskip\noindent\emph{Case 1. $a=0$.}
By~\eqref{eq:A} this case occurs only for $y=\sqrt t$.
Equation~\eqref{eq:comp} shows that $P_A(X,1)$ and $P_B(X,1)$
differ at most in their constant terms. The map
$x\mapsto x^4+bx^2+cx$ is $\F_2$-linear, so each of its nonempty
fibers is a coset of its kernel. One fiber contains all four points
of $A$, and no fiber can have more than four points. Hence the
kernel has size four and the $q/4$ fibers are exactly the candidates.
Removing $A$ itself leaves $q/4-1$ completions. Each such
$B$ is an affine plane parallel to $A$, and $A\cup B$ is an affine
$3$-flat.

\smallskip\noindent\emph{Case 2. $a\ne0$.}
Divide the coordinates by $a$ as in \secno{sec:four} and use
$a=1$, $b=e_2(A)$ and $c=e_3(A)$ for the normalized set. For
$h\in F$, substituting $a=1$ into~\eqref{eq:fourtrans} gives
\begin{equation}\label{eq:translate4}
     e_1(A+h)=1,\qquad e_2(A+h)=b+h,\qquad e_3(A+h)=c+h^2 .
\end{equation}
In particular, the identity
$e_2(A+h)^2+e_3(A+h)=(b+h)^2+c+h^2=b^2+c$ shows that this
combination of the coefficients is unchanged by translation.

For any two distinct elements $r_1,r_2$ of $R(A)$, we claim that
\begin{equation}\label{eq:n4}
                 b^2+c=r_1^2+r_1r_2+r_2^2.
\end{equation}
Since both sides are invariant under translation, we may write
$A=\{0,d_1,d_2,1+d_1+d_2\}$ with $r_i=d_i^2+d_i$ for $i=1,2$,
by~\eqref{eq:pairprod} in \lem{lem:translation}. Then
\[
 b=d_1d_2+r_1+r_2,\qquad c=d_1d_2(1+d_1+d_2).
\]
Consequently
\[
 b^2+c=r_1^2+r_2^2+d_1d_2(d_1+1)(d_2+1)
       =r_1^2+r_1r_2+r_2^2,
\]
which proves~\eqref{eq:n4}.

\begin{lemma}\label{lem:initial}
Summed over all $q-4$ choices of $y$ with $a_y\ne0$ in~\eqref{eq:A},
the number of candidates, including those intersecting $A$, is
$(q^2+32)/24$.
\end{lemma}
\begin{proof}
With $a=1$, equations~\eqref{eq:comp} require $e_2(B)=b+1$ and
$e_3(B)=c+1$. In particular,
\[
        e_2(B)^2+e_3(B)=(b+1)^2+c+1=b^2+c .
\]
Conversely, in any translation class of sum one having invariant
$b^2+c$, equation~\eqref{eq:translate4} gives a unique translate
$B$ with $e_2(B)=b+1$. Its third coefficient must then be
$b^2+c+(b+1)^2=c+1$. Each such class therefore gives exactly one
candidate.

Write $R(A)=kW_0^\times$ as in~\eqref{eq:k}. Equations~\eqref{eq:Ns}
and~\eqref{eq:n4} give $b^2+c=k^2N_4(W_0)=k^2$. For a candidate
class with products $k'W^\times$ as in \lem{lem:normalize}(ii),
the same argument gives $(k')^2=k^2$, whence $k'=k$.
Thus for a fixed $W\in\W_4$ the possible factors are precisely
the nonzero elements of $W^\perp\cap W_0^\perp$. Each such factor
occurs for exactly four choices of $y$ by \lem{lem:normalize}(iii).

By \lem{lem:normalize}(i), the dimension of $W+W_0$ over $\F_2$
is two if $W=W_0$ and four otherwise. Since
$W^\perp\cap W_0^\perp=(W+W_0)^\perp$, the two intersection sizes
are $q/4$ and $q/16$, respectively. There are
$(q-2)/6-1=(q-8)/6$ choices of $W\ne W_0$. The total number is
\begin{align*}
 4\sum_{W\in\W_4} \bigl(|W^\perp\cap W_0^\perp|-1\bigr)
 &=4\left[\frac q4-1+
              \frac{q-8}{6}\left(\frac q{16}-1\right)\right]\\
 &=\frac{q^2+32}{24}. \qedhere
\end{align*}
\end{proof}

\Needspace{9\baselineskip}
\subsubsection{A cubic equation for each prescribed common point}

Still assuming $a=1$, we obtain from~\eqref{eq:comp} that
\[
         P_A(X,1)+P_B(X,1)=X^2+X+e_4(A)+e_4(B).
\]
Two distinct common roots would have sum one. Since the sum of
$A$ is also one, its other two elements would be equal. Hence
$|A\cap B|\le1$. We may count the candidates to be discarded
separately for each of the four points of $T$.

We use the following form of Williams's criterion for the splitting
of a cubic over a field of characteristic two.

\begin{lemma}\label{lem:cubic}
Let $a,b\in F$ with $b\ne0$. The polynomial $Y^3+aY+b$ has
three distinct roots in $F$ if and only if a root of
\begin{equation}\label{eq:resolvent}
                      Z^2+bZ+a^3=0
\end{equation}
belongs to $K\setminus F$ and is a cube in $K^*$.
\end{lemma}
\begin{proof}
For odd $m$, Williams~\cite[Th.~1, eq.~(2.1)]{Williams} gives the
two conditions $\Tr(a^3/b^2)=\Tr(1)=1$ and that both roots
of~\eqref{eq:resolvent} are cubes in $K$.
Upon dividing~\eqref{eq:resolvent} by $b^2$, we obtain
\[
                     (Z/b)^2+Z/b=a^3/b^2.
\]
By \lem{lem:trace} the trace condition is equivalent to the absence
of a root in $F$. The two roots are then nonzero conjugates in
$K\setminus F$. Since the $q$th power of a cube is again a cube,
it suffices to test either root.
\end{proof}

\begin{lemma}\label{lem:intersection}
For each prescribed point of $T$, exactly $(q-8)/6$ candidates
counted in \lem{lem:initial} meet $A$ at the image of that point.
\end{lemma}
\begin{proof}
First move the prescribed point of $T$ to $\infty$ by a projective
transformation. This change of coordinates preserves the number
being counted. Indeed, for each choice of distinguished point,
two maps sending it to $\infty$ differ by an affine map.
If the four-set has nonzero sum, scaling both images to sum one
leaves only a translation between them. By~\eqref{eq:translate4}
this translation preserves the differences of the second and third
elementary symmetric functions in~\eqref{eq:comp}, as well as the common point.

Translate the three other points by their sum so that their new
sum is zero. They now have the form $r,s,r+s$ and their second
elementary symmetric function is $N_4(r,s)\ne0$. Scaling them by
$1/\sqrt{N_4(r,s)}$ makes this function one. Thus we may take
$T=\{\infty,t_1,t_2,t_3\}$, where
\begin{equation}\label{eq:threefixed}
              \prod_{i=1}^3(Z+t_i)=Z^3+Z+C,\qquad C\ne0 .
\end{equation}
Here $C\ne0$ since three distinct elements with sum zero cannot
include zero.

\smallskip\noindent\emph{Reduction to a cubic.}
For a proposed distinguished point $u\in F$, put $D=u^3+u+C$
and $E=u^2+1$. We require $D\ne0$ to exclude the $t_i$.
Replacing $Z$ by $Z+u$ in~\eqref{eq:threefixed} gives
\[
             \prod_{i=1}^3(Z+u+t_i)=Z^3+uZ^2+EZ+D .
\]
Hence the three reciprocals $1/(u+t_i)$ have elementary symmetric
functions $E/D,u/D,1/D$, in that order. The fourth point, the
image of $\infty$ under inversion, is zero. Its inclusion does not
change these functions. To normalize the sum to one we require
$E\ne0$ and scale by $D/E$. This gives
\begin{equation}\label{eq:recip4}
 A=\{0\}\cup\left\{\frac{D}{E(u+t_i)}:1\le i\le3\right\},
 \qquad b=\frac{uD}{E^2},\qquad c=\frac{D^2}{E^3}.
\end{equation}
By~\eqref{eq:comp}, a candidate containing zero must have its
other three points as the distinct nonzero roots of
$X^3+X^2+(b+1)X+c+1$. With $Y=E(X+1)$, we have
\begin{align*}
 E^3\bigl(X^3+X^2+(b+1)X+c+1\bigr)
     &=Y^3+E^2bY+E^3(b+c)\\
     &=Y^3+uDY+D(uE+D),
\end{align*}
where the last equality follows from~\eqref{eq:recip4}.
Since $uE+D=C$, the required equation is
\begin{equation}\label{eq:Qu}
                 Q_u(Y)=Y^3+uDY+CD=0 .
\end{equation}
The value $X=0$ corresponds to $Y=E$. Thus we need three distinct
roots in $F$, none equal to $E$. Each admissible $u$ determines
one candidate, since the three roots are unordered.

\smallskip\noindent\emph{The quadratic resolvent.}
We first count all $u$ with $D\ne0$ for which~\eqref{eq:Qu}
has three distinct roots in $F$, and treat the restrictions on
$E$ afterwards. Applying \lem{lem:cubic} to~\eqref{eq:threefixed}
shows that $Z^2+CZ+1$ has no root in $F$. By \lem{lem:trace},
$\Tr(1/C^2)=1$. Put $d=1/\sqrt C$. Since $d^4=1/C^2$, we have
$\Tr(d)=1$.

For each $u$, choose $v\in K$ with $v^2+v=du$. Substitution of
$a=uD$ and $b=CD$ into~\eqref{eq:resolvent} gives the quadratic
$Z^2+CDZ+(uD)^3=0$. Its roots are
\begin{equation}\label{eq:Aroots}
             A_0=D(Cv^4+u^3),\qquad A_1=D(C(v+1)^4+u^3).
\end{equation}
Indeed, $A_0+A_1=CD$. Using $C^2(v^8+v^4)=C^2d^4u^4=u^4$ gives
\[
 A_0A_1=D^2\bigl(C^2(v^8+v^4)+Cu^3+u^6\bigr)
       =D^2u^3(u+C+u^3)=(uD)^3.
\]
The two solutions of $v^2+v=du$ are $v,v+1$. If $v\in F$ then
$A_0,A_1\in F$, which precludes splitting into three linear factors
by \lem{lem:cubic}. Otherwise $v^q=v+1$, so $A_0^q=A_1\ne A_0$
when $D\ne0$. It remains to test when $A_0$ is a cube.

\smallskip\noindent\emph{Counting cubes on the unit circle.}
Let $\mathcal T=\{v\in K:v^q=v+1\}$ and
$U=\{z\in K^*:z^{q+1}=1\}$. Since $\Tr(d)=1$, a root $\rho$ of
$\rho^2+\rho=d$ belongs to $\mathcal T$ by \lem{lem:trace}.
In particular $\mathcal T=\rho+F$. For each $v\in\mathcal T$,
the element $u=v(v+1)/d$ belongs to $F$.

Set $f(v)=v^3+d(v+1)$. Using $v(v+1)=du$ and $C=d^{-2}$ gives
\begin{equation}\label{eq:factorD}
\begin{aligned}
 f(v)f(v+1)
   &=v^3(v+1)^3+d\bigl(v^4+(v+1)^4\bigr)+d^2v(v+1)\\
   &=d^3u^3+d+d^3u=d^3D,\\
 v^3f(v+1)&=v^3(v+1)^3+dv^4=d^3(u^3+Cv^4).
\end{aligned}
\end{equation}
Since $\rho+d=\rho^2$ and $\rho+d(\rho+1)=\rho^3$, expansion
of $\rho f(v+1)+(\rho+1)f(v)$ gives
$v^3+\rho v^2+(\rho+d)v+\rho+d(\rho+1)=(v+\rho)^3$.
Replacing $v$ by $v+1$ gives the second equality in
\begin{equation}\label{eq:cubes}
 \begin{aligned}
 \rho f(v+1)+(\rho+1)f(v)&=(v+\rho)^3,\\
 (\rho+1)f(v+1)+\rho f(v)&=(v+\rho+1)^3 .
 \end{aligned}
\end{equation}
For $v\in\mathcal T$ we have $f(v)^q=f(v+1)$. If either factor
were zero, both right sides of~\eqref{eq:cubes} would be zero,
a contradiction. In particular~\eqref{eq:factorD} gives $D\ne0$.

Define $R(v)=f(v+1)/f(v)$ on $\mathcal T$ and $R(\infty)=1$.
Then $R(v)^q=R(v)^{-1}$, so $R(v)\in U$. Taking the ratio
in~\eqref{eq:cubes} gives the projective identity
\begin{equation}\label{eq:R}
 \frac{\rho R(v)+\rho+1}{(\rho+1)R(v)+\rho}
       =\left(\frac{v+\rho}{v+\rho+1}\right)^3 .
\end{equation}
As $v$ runs through $\mathcal T\cup\{\infty\}$, the fraction
inside the cube on the right runs through $P$ exactly once, since
$\mathcal T=\rho+F$. Cubing permutes $P$ because
$\gcd(3,q-1)=1$. The linear fractional map on the left has
determinant $\rho^2+(\rho+1)^2=1$. Thus~\eqref{eq:R} implies
that $R$ is injective, and hence bijective onto $U$ since both
sets have $q+1$ elements.

From~\eqref{eq:Aroots} and~\eqref{eq:factorD},
\[
 A_0=\frac{D v^3 f(v+1)}{d^3},\qquad
 A_0^{q-1}=\left(\frac{v+1}{v}\right)^3
                     \frac{f(v)}{f(v+1)}
          =\left(\frac{v+1}{v}\right)^3 R(v)^{-1}.
\]
The map $z\mapsto z^{q-1}$ from $K^*$ onto $U$ has kernel $F^*$.
All elements of $F^*$ are cubes. Thus $A_0$ is a cube in $K^*$
if and only if $A_0^{q-1}$ is a cube in $U$. Indeed, if
$A_0^{q-1}=(z^{q-1})^3$, then $A_0/z^3\in F^*$.
Since $(v+1)/v=v^{q-1}\in U$, the test reduces to $R(v)\in U^3$.

The cyclic group $U$ has order $q+1$, divisible by three.
Exactly $(q+1)/3$ images under $R$ are cubes, including
$R(\infty)=1$. Each finite pair $v,v+1$ determines the same $u$
and contributes either twice or not at all, since
$R(v+1)=R(v)^{-1}$. These are the only two preimages of $u$.
By \lem{lem:cubic} the number of $u$ with $D\ne0$ for which
\eqref{eq:Qu} has three distinct roots in $F$ is therefore
\begin{equation}\label{eq:split4}
               \frac12\left(\frac{q+1}{3}-1\right)=\frac{q-2}{6}.
\end{equation}

\smallskip\noindent\emph{Exceptional values.}
The condition $E=0$ is equivalent to $u=1$. In this case $D=C$
and
\[
          Q_1(\sqrt C\,Z)=C\sqrt C\,(Z^3+Z+\sqrt C).
\]
By~\eqref{eq:threefixed} the last cubic has the three distinct
roots $\sqrt{t_i}$, so $u=1$ must be removed from~\eqref{eq:split4}.
For the other restriction, using $D=uE+C$ in~\eqref{eq:Qu} gives
\[
       Q_u(E)=E^3+D(uE+C)=E^3+D^2=E^2+C^2 .
\]
If $Q_u(E)=0$, then $u=1+\sqrt C$ and
$\Tr(du)=\Tr(d+1)=1+1=0$. By \lem{lem:trace} both solutions of
$v^2+v=du$ lie in $F$, so this value of $u$ was already excluded.
Thus the number in~\eqref{eq:split4} decreases by exactly one,
giving $(q-2)/6-1=(q-8)/6$ candidates through the prescribed point.
\end{proof}

\begin{proposition}\label{prop:count4}
Every four-subset of $P$ is contained in $(q^2-10q+136)/24$
members of $\D_4$.
\end{proposition}
\begin{proof}
The case $a_y=0$ contributes $q/4-1$ completions. For $a_y\ne0$,
\lem{lem:initial} counts all candidates. Each intersecting
candidate has a unique common point with $A$, so \lem{lem:intersection}
requires us to subtract $4(q-8)/6$. By \lem{lem:point4} no block
is counted for two distinguished points. The required number is
\begin{equation}\label{eq:count4}
      \left(\frac q4-1\right)+\frac{q^2+32}{24}
       -4\,\frac{q-8}{6}=\frac{q^2-10q+136}{24}. \qedhere
\end{equation}
\end{proof}

\subsection{The support design of \texorpdfstring{$\C_\s$}{the second code}}\label{sec:sigma}

Fix $T=\{\infty,0,1,t\}$ as in \secno{sec:four}.
For a proposed distinguished point $y\notin T$, let $A$ be the
image of $T$ in~\eqref{eq:A}, scaled to have sum one when $a_y\ne0$.
By \lem{lem:pointS}, a four-set $B$ disjoint from $A$ completes
$A$ to a block with distinguished point $\infty$ if and only if
\begin{equation}\label{eq:sameS}
 p_1(B)=p_1(A),\qquad p_{1+\s}(B)=p_{1+\s}(A),\qquad
 p_{1+2\s}(B)=p_{1+2\s}(A).
\end{equation}
Indeed, for disjoint sets the power sums add, and in characteristic
two their sum is zero precisely when the two values agree.

In counting the solutions of~\eqref{eq:sameS}, it suffices to exclude
$B=A$. To see this, suppose $B\ne A$ and $A\cap B\ne\varnothing$.
Then $A\triangle B$ has two, four, or six points. The terms of the
common points cancel in characteristic two, so the three power sums
in~\eqref{eq:affS} are zero on $A\triangle B$. Applying~\eqref{eq:fivesums}
gives all eight nonconstant checks in~\eqref{eq:columns}. The constant check also
holds because $|A\triangle B|$ is even. Thus the columns indexed
by $A\triangle B$ sum to zero, contrary to \lem{lem:seven}.

\Needspace{9\baselineskip}
\subsubsection{Four-sets of sum zero}

We first show that the two power sums of orders $1+\s$ and
$1+2\s$ determine the direction of an affine binary plane.

\begin{lemma}\label{lem:plane}
Let $W=\pair{a}{b}\in\W_\s$ and put $U=a^2b+ab^2$. Then $U$
depends only on $W$, and
\begin{align}
 W&=\{z\in F:z^2+z=Uz^\s\},\label{eq:plane}\\
 ab^{2\s}+ba^{2\s}&=1+U^{\s+1}.\label{eq:U2}
\end{align}
In particular, distinct members of $\W_\s$ have distinct values of $U$.
\end{lemma}
\begin{proof}
The product of the three nonzero elements of $W$ is
$ab(a+b)=U$, so $U$ is nonzero and independent of the basis.
By~\eqref{eq:Ns} and the Frobenius identity in~\eqref{eq:frob},
\begin{equation}\label{eq:basisS}
 ab^\s+a^\s b=1,\qquad a^\s b^2+a^2b^\s=1 .
\end{equation}
Multiplying the two equalities by $a^2$ and $a$, respectively,
and adding gives
\[
 a^2+a=a^2(ab^\s+a^\s b)+a(a^\s b^2+a^2b^\s)
       =a^\s(a^2b+ab^2)=Ua^\s .
\]
Interchanging $a$ and $b$ gives $b^2+b=Ub^\s$. Since the equation
$z^2+z=Uz^\s$ is linear over $\F_2$, it holds throughout $W$.

Conversely, raising this equation to the power $\s$ gives
$z^{2\s}+z^\s=U^\s z^2$. Substituting $z^\s=(z^2+z)/U$ yields
\[
 (z^2+z)^2+U(z^2+z)=U^{\s+2}z^2,
 \qquad z^4+(1+U+U^{\s+2})z^2+Uz=0.
\]
This quartic already has the four elements of $W$ as roots, proving
\eqref{eq:plane}. For $z=a,b$, substitute
$z^{2\s}=z^\s+U^\s z^2$ and use~\eqref{eq:basisS} to obtain
\[
 ab^{2\s}+ba^{2\s}=ab^\s+ba^\s+U^\s(ab^2+ba^2)
                    =1+U^{\s+1}.
\]
This proves~\eqref{eq:U2}.
\end{proof}

Consider the unique value $y=\sqrt t$ for which $a_y=0$
in~\eqref{eq:A}. A four-set of sum zero, translated to contain
zero, has the form $\{0,a,b,a+b\}$. Thus both sets in
\eqref{eq:sameS} are affine binary planes. For $j\in\{\s,2\s\}$
and $c\in F$, expansion in characteristic two gives
\[
 \sum_{x\in\{0,a,b,a+b\}}(x+c)^{1+j}
   =a^{1+j}+b^{1+j}+(a+b)^{1+j}=ab^j+ba^j .
\]
The terms involving $c$ cancel because both the cardinality and
the sum of the four elements are zero in $F$. For $j=\s$ the
common value in~\eqref{eq:sameS} is nonzero by~\eqref{eq:Ns}.
Since $x\mapsto x^{1+\s}$ permutes $F$, we may scale both planes
by the same factor to make this value one.

The two direction spaces now lie in $\W_\s$. For $j=2\s$, equality
of the sums and~\eqref{eq:U2} give equality of the $(1+\s)$th powers
of the corresponding $U$ values. Hence the values themselves agree,
and~\eqref{eq:plane} shows that the directions are equal. Conversely,
every coset of this common direction gives the required power sums.
Excluding $A$ leaves $q/4-1$ completions. The union of any two
distinct cosets is an affine $3$-flat over $\F_2$.

\Needspace{9\baselineskip}
\subsubsection{Four-sets of sum one}

For the other $q-4$ values of $y$, we have $A=a_y^{-1}A_y$.
By~\eqref{eq:sameS}, the required set $B$ also has sum one.
We first determine which translation classes of four-sets
contain a solution. For a four-set $A$ of sum one, put
\begin{equation}\label{eq:invariants}
 \begin{aligned}
 I(A)&=p_{1+2\s}(A)+p_{1+\s}(A)+p_{1+\s}(A)^\s+p_{1+\s}(A)^2,\\
 J(A)&=\Tr\bigl(p_{1+\s}(A)\bigr).
 \end{aligned}
\end{equation}

\begin{lemma}\label{lem:two}
Let $A$ and $B$ be four-sets of sum one. A translate of $B$
satisfies~\eqref{eq:sameS} if and only if $I(B)=I(A)$ and
$J(B)=J(A)$. In this case exactly two translates do so.
Moreover, for $A=\{0,d_1,d_2,1+d_1+d_2\}$ and
$r_i=d_i^2+d_i$ with $i=1,2$, we have
\begin{equation}\label{eq:ij}
           I(A)=[r_1,r_2],\qquad
           J(A)=1+\Tr(d_1d_2^\s+d_1^\s d_2).
\end{equation}
\end{lemma}
\begin{proof}
For $c\in F$ and $j\in\{\s,2\s\}$, the equality $p_1(B)=1$ gives
\begin{equation}\label{eq:shiftS}
 p_{1+j}(B+c)+p_{1+j}(B)
    =c\sum_{x\in B}x^j+c^j\sum_{x\in B}x=c+c^j.
\end{equation}
Inserting~\eqref{eq:shiftS} in~\eqref{eq:invariants} gives
\begin{align*}
 I(B+c)+I(B)&=(c+c^{2\s})+(c+c^\s)+(c^\s+c^2)+(c^2+c^{2\s})=0,\\
 J(B+c)+J(B)&=\Tr(c+c^\s)=0 .
\end{align*}
Thus both equalities in the statement are necessary.

By~\eqref{eq:shiftS}, the second equation of~\eqref{eq:sameS}
for $B+c$ is equivalent to
\[
 c+c^\s=p_{1+\s}(A)+p_{1+\s}(B).
\]
By \lem{lem:trace}, this equation has exactly two solutions if
$J(A)=J(B)$ and none otherwise. For either solution, the last
three terms in the expression for $I(B+c)$ in~\eqref{eq:invariants}
agree with the corresponding terms for $A$. Thus $I(B)=I(A)$
gives the last equation of~\eqref{eq:sameS}. The two translates
are distinct, since a nonzero translation fixing $B$ would split
it into two pairs of the same sum, forcing $p_1(B)=0$.

To evaluate $I(A)$, use $x^{\s^2}=x^2$ and expand
\begin{align*}
 \sum_{x\in A}(x^2+x)^{1+\s}
   &=\sum_{x\in A}(x^{2+2\s}+x^{1+2\s}+x^{2+\s}+x^{1+\s})\\
   &=p_{1+\s}(A)^2+p_{1+2\s}(A)+p_{1+\s}(A)^\s+p_{1+\s}(A)=I(A).
\end{align*}
For the displayed choice of $A$, the pair products in~\eqref{eq:pairprod}
are $r_1,r_2,r_1+r_2$. These, together with zero, are the four
values of $x^2+x$ on $A$. Hence the left side equals
$r_1^{1+\s}+r_2^{1+\s}+(r_1+r_2)^{1+\s}=[r_1,r_2]$ by~\eqref{eq:Ns}.
Finally,
\[
 p_{1+\s}(A)=1+d_1+d_2+d_1^\s+d_2^\s+d_1d_2^\s+d_1^\s d_2 .
\]
Taking traces and using $\Tr(d_i^\s)=\Tr(d_i)$ and $\Tr(1)=1$
proves the second identity of~\eqref{eq:ij}.
\end{proof}

By Lemmas~\ref{lem:translation} and~\ref{lem:normalize}, we can
write $R(A)=kW^\times$ uniquely, with $W=\pair{a}{b}\in\W_\s$
and $k\in W^\perp\setminus\{0\}$. Applying~\eqref{eq:ij} to the
two products $ka,kb$ gives
\begin{equation}\label{eq:determineK}
             I(A)=[ka,kb]=k^{1+\s}[a,b]=k^{1+\s}.
\end{equation}
Thus equality of the first invariant forces the same $k$ for both
classes. It remains to compare $J$ for this $k$ and two possibly
different planes.

For any $k\in W^\perp$, \lem{lem:trace} allows us to choose
$d_a,d_b\in F$ satisfying
\begin{equation}\label{eq:rootsS}
               d_a^2+d_a=ka,\qquad d_b^2+d_b=kb .
\end{equation}
For any $d,e\in F$, trace invariance gives
$\Tr(d^\s e)=\Tr((d^\s e)^\s)=\Tr(d^2e^\s)$.
Adding $\Tr(de^\s)$ and then interchanging $d,e$ yields
\begin{equation}\label{eq:trace}
 \Tr((d^2+d)e^\s)=\Tr(de^\s+d^\s e)=\Tr((e^2+e)d^\s).
\end{equation}
Set $y_a=d_a^\s$ and $y_b=d_b^\s$. By~\eqref{eq:rootsS}
and~\eqref{eq:trace}, we may define
\begin{equation}\label{eq:Q}
       Q_W(k)=\Tr(ka\,y_b)=\Tr(d_a d_b^\s+d_a^\s d_b).
\end{equation}
For $k\ne0$, any choices in~\eqref{eq:rootsS} yield a representative
$\{0,d_a,d_b,1+d_a+d_b\}$ of the class specified by $kW^\times$,
by \lem{lem:translation}. Therefore~\eqref{eq:ij} gives
$Q_W(k)=J(A)+1$ independently of the chosen roots and basis.
Also $Q_W(0)=0$. Choosing a linear right inverse of $x\mapsto x^2+x$
on its image over $\F_2$ makes $d_a,d_b$ linear in $k$.
Thus~\eqref{eq:Q} defines a quadratic form over $\F_2$ on $W^\perp$.

\Needspace{9\baselineskip}
\subsubsection{Counting the equal values of the quadratic forms}

\begin{lemma}\label{lem:balance}
Let $W,W'$ be distinct members of $\W_\s$ and
$L=W^\perp\cap(W')^\perp$. Then
\[
             |\{k\in L:Q_W(k)=Q_{W'}(k)\}|=q/32.
\]
\end{lemma}
\begin{proof}
By \lem{lem:normalize}(i), $W\cap W'=\{0\}$. Since the trace
pairing is nondegenerate, $L=(W+W')^\perp$ has binary dimension
$m-4$ and size $q/16$. We construct $k_0\in L$ such that adding
$k_0$ interchanges the zeros and ones of $Q_W+Q_{W'}$ on $L$.

\smallskip\noindent\emph{Step 1. Expressing $Q_W$ in two coordinates.}
For $W=\pair{a}{b}$, retain the notation of~\eqref{eq:Q} and put
\begin{equation}\label{eq:coordsS}
            u=a y_b+b y_a,\qquad v=a^\s y_b+b^\s y_a .
\end{equation}
By~\eqref{eq:basisS}, $a^\s u+av=(a^\s b+ab^\s)y_a=y_a$,
and likewise $b^\s u+bv=y_b$. For $z\in\{a,b\}$ we thus have
$y_z=z^\s u+zv$. On raising~\eqref{eq:rootsS} to the power $\s$
we obtain $y_z^2+y_z=(kz)^\s$. Substituting for $y_z$ gives
\begin{align*}
 0&=z^{2\s}u^2+z^2v^2+z^\s u+zv+k^\s z^\s\\
  &=z^\s(u^2+u+k^\s+Uv)+z^2(v^2+v+U^\s u^2),
\end{align*}
where the second equality uses $z=z^2+Uz^\s$ from~\eqref{eq:plane}
and $z^{2\s}=z^\s+U^\s z^2$. The coefficient matrix of the two
parenthesized expressions has determinant $a^\s b^2+b^\s a^2=1$
by~\eqref{eq:basisS}. Hence the two original equations for $y_a,y_b$
are equivalent to
\begin{equation}\label{eq:uv}
                 u^2+u=k^\s+Uv,\qquad v^2+v=U^\s u^2 .
\end{equation}
In particular, any solution $k,u,v$ of~\eqref{eq:uv} yields
$y_z^2+y_z=(kz)^\s$ for $z=a,b$. By \lem{lem:trace},
$\Tr(kz)=\Tr((kz)^\s)=0$ for both $z$, proving $k\in W^\perp$.

Taking the $\s$th power inside the last trace in~\eqref{eq:Q}
gives $Q_W(k)=\Tr(y_a y_b^\s+y_a^\s y_b)$. Since
$y_z^\s=z^2u^\s+z^\s v^\s$, expansion gives
\begin{align*}
 y_a y_b^\s+y_a^\s y_b
 &= (a^\s b^2+a^2 b^\s)u^{1+\s}+(ab^2+a^2b)u^\s v\\
 &\quad +(a b^\s+a^\s b)v^{1+\s}
            +(a^\s b^\s+a^\s b^\s)uv^\s.
\end{align*}
Using~\eqref{eq:basisS} and $U=ab^2+a^2b$, we conclude that
\begin{equation}\label{eq:Qexplicit}
            Q_W(k)=\Tr\bigl(u^{\s+1}+Uu^\s v+v^{\s+1}\bigr).
\end{equation}

\smallskip\noindent\emph{Step 2. Computing the polar form.}
For $z\in W^\perp$, write $y_b(z)$ for the value obtained with
$z$ in place of $k$. The sum $y_b+y_b(z)$ is an admissible choice
for $k+z$ by additivity in~\eqref{eq:rootsS}. In~\eqref{eq:trace}
take $d=d_a$ and let $e$ satisfy $e^2+e=zb$ and $e^\s=y_b(z)$.
Then $\Tr(ka\,y_b(z))=\Tr(zb\,y_a)$. Applying~\eqref{eq:Q}
and~\eqref{eq:coordsS} now gives
\begin{align}
 Q_W(k+z)+Q_W(k)+Q_W(z)
 &=\Tr\bigl(ka\,y_b(z)+za\,y_b\bigr)\notag\\
 &=\Tr\bigl(zb\,y_a+za\,y_b\bigr)=\Tr(zu).\label{eq:polar}
\end{align}
Changing the chosen roots in~\eqref{eq:rootsS} adds an element of
$W$ to $u$, which does not change $\Tr(zu)$.

\smallskip\noindent\emph{Step 3. Finding a translation common to both planes.}
By~\eqref{eq:polar}, the polar terms cancel on $L$ if the systems
\eqref{eq:uv} for $W$ and $W'$ admit the same $k_0$ and $u$.
Write $U'$ for the value associated with $W'$. By \lem{lem:plane}
and the bijectivity of the $(1+\s)$th power map,
$\Delta=U^{\s+1}+(U')^{\s+1}\ne0$. To ensure $Uv=U'v'$, take
$v=U'c$ and $v'=Uc$. The second equations in~\eqref{eq:uv}
give the same $u^2$ precisely when
\begin{align*}
 0&=(U')^\s(v^2+v)+U^\s((v')^2+v')\\
  &=c^2\bigl((U')^{\s+2}+U^{\s+2}\bigr)
        +c\bigl((U')^{\s+1}+U^{\s+1}\bigr)
   =c^2\Delta^\s+c\Delta .
\end{align*}
Since $\Delta\ne0$, dividing by $c\Delta^\s$ for $c\ne0$
gives $c=\Delta^{1-\s}$. With this choice, define
$u$ and $k_0$ by
\[
       u^2=\frac{v^2+v}{U^\s}
           =\frac{(v')^2+v'}{(U')^\s},\qquad
       k_0^\s=u^2+u+Uv=u^2+u+U'v'.
\]
Both power maps are bijective on $F$. By the converse in Step~1,
the two systems imply $k_0\in L$. Using~\eqref{eq:Qexplicit} for
the two planes, the terms in $u^{\s+1}$ cancel, as do the mixed
terms since $Uv=U'v'$. Consequently,
\begin{align*}
 Q_W(k_0)+Q_{W'}(k_0)
 &=\Tr\bigl(v^{\s+1}+(v')^{\s+1}\bigr)
   =\Tr(c^{\s+1}\Delta)=\Tr(1)=1 .
\end{align*}
Indeed, $c^{1+\s}\Delta=\Delta^{2-\s^2}=1$ and $m$ is odd.
For each $z\in L$, adding the two instances of~\eqref{eq:polar}
at $k=k_0$ therefore gives
\[
 Q_W(z+k_0)+Q_{W'}(z+k_0)=Q_W(z)+Q_{W'}(z)+1.
\]
Thus exactly $|L|/2=q/32$ elements give equal values.
\end{proof}

\Needspace{9\baselineskip}
\subsubsection{The number of blocks through four points}

\begin{proposition}\label{prop:countS}
Every four-subset of $P$ is contained in $(q^2-10q+136)/24$
members of $\D_\s$.
\end{proposition}
\begin{proof}
For $a_y=0$, the argument following \lem{lem:plane} gives
$q/4-1$ completions. For $a_y\ne0$, let $R(A)=kW_0^\times$ as
in~\eqref{eq:k}. By \lem{lem:normalize}(ii) and~\eqref{eq:determineK},
every candidate class has $R(B)=kW^\times$ for some $W\in\W_\s$.
We separate these classes according to their planes.

If $W=W_0$, \lem{lem:translation} puts $B$ in the class of $A$.
By~\eqref{eq:shiftS} and \lem{lem:two}, the only translates with
the required sums are $A$ and $A+1$. The latter is the unique
completion in this class. There are $q-4=4(q/4-1)$ such $y$.

If $W\ne W_0$, \lem{lem:two} and~\eqref{eq:Q} require
$Q_W(k)=Q_{W_0}(k)$ on $W^\perp\cap W_0^\perp$. The zero element
is counted in \lem{lem:balance} but excluded by~\eqref{eq:k},
leaving $q/32-1$ choices of $k$. By \lem{lem:normalize}(iii)
each occurs for four choices of $y$. Each choice gives exactly
two translates by \lem{lem:two}. Both are disjoint from $A$ by
the argument following~\eqref{eq:sameS}. Finally,
\lem{lem:normalize}(i) gives $(q-2)/6-1=(q-8)/6$ choices for $W$.

By the uniqueness in \lem{lem:pointS}, each block occurs exactly
once. Adding the three contributions gives
\begin{equation}\label{eq:countS}
 \frac q4-1+4\left(\frac q4-1\right)
     +4\cdot2\cdot\frac{q-8}{6}\left(\frac q{32}-1\right)
       =\frac{q^2-10q+136}{24}. \qedhere
\end{equation}
\end{proof}

\Needspace{16\baselineskip}
\subsection{Parameters of the two codes and their support designs}

Combining Propositions~\ref{prop:count4} and~\ref{prop:countS}
gives our first main result.

\begin{theorem}\label{th:main}
Let $q=2^m$ with $m\ge5$ odd. For each $\tau\in\{4,\s\}$, the
cyclic code $\C_\tau$ has parameters $[q+1,q-8,8]_q$, and its
minimum-weight supports form a simple design
\begin{equation}\label{eq:main}
       4\text{-}\left(q+1,8,\frac{q^2-10q+136}{24}\right)
\end{equation}
of strength exactly four. The number of codewords of weight eight is
\[
       A_8(\C_\tau)=
       \frac{(q-1)(q^2-10q+136)}{24\binom84}\binom{q+1}{4}.
\]
\end{theorem}
\begin{proof}
By~\eqref{eq:count4} and~\eqref{eq:countS}, the number of blocks
through $T$ is positive and independent of $t$ for both exponents.
Together with Lemmas~\ref{lem:projective} and~\ref{lem:seven},
this proves $d(\C_\tau)=8$ and the $4$-design assertion
in~\eqref{eq:main}. Write $\lambda_4=(q^2-10q+136)/24$.
If the strength were at least five, each block containing a given
four-set would extend it to four five-sets. By the second identity in~\eqref{eq:incidence} with
$i=4$, $v=q+1$ and $k=8$, we would have
\[
 (q-3)\lambda_5=4\lambda_4,\qquad
 \lambda_5=\frac{q^2-10q+136}{6(q-3)}
           =\frac{(q-3)(q-7)+115}{6(q-3)}.
\]
This would imply $q-3\mid115$, which fails for $q=32$ and for
$q\ge128$. Thus the strength is exactly four.

By~\eqref{eq:incidence}, counting pairs $(T,S)$ with $|T|=4$, $S\in\D_\tau$ and $T\subset S$
gives $|\D_\tau|\binom84=\lambda_4\binom{q+1}4$. Each support
contributes $q-1$ words by \lem{lem:seven}, so
\[
 A_8(\C_\tau)=(q-1)|\D_\tau|
       =\frac{(q-1)(q^2-10q+136)}{24\binom84}\binom{q+1}4 .
\]
Finally, $\dim_F\C_\tau=q-8$ by~\eqref{eq:dim}.
\end{proof}

\section{Comparison of the two support designs}\label{sec:comparison}

\subsection{A common subdesign}\label{sec:common}

An affine $3$-flat in $F$ is a translate of a three-dimensional
$\F_2$-subspace. Let $\A$ denote the set of all images of such flats
under $\PGL(2,q)$. Put $\R_\tau=\D_\tau\setminus\A$.

\begin{proposition}\label{prop:flats}
The family $\A$ is a common simple $4$-$(q+1,8,5(q-4)/4)$
subdesign of $\D_4$ and $\D_\s$. For $m\ge7$, each $\R_\tau$ forms
a simple design with parameters
\begin{equation}\label{eq:rem}
                 4\text{-}\left(q+1,8,\frac{(q-8)(q-32)}{24}\right).
\end{equation}
\end{proposition}
\begin{proof}
For a binary subspace $V$ of $F$ put
$L_V(X)=\prod_{v\in V}(X+v)$. By Lidl and Niederreiter~\cite[Th.~3.52]{LN},
$L_V$ is a linearized polynomial. To see this directly, start
with $L_{\{0\}}(X)=X$. If $L_V$ is additive and $u\notin V$,
the two cosets $V$ and $u+V$ give
\begin{align*}
 L_{V+\F_2u}(X)&=L_V(X)L_V(X+u)\\
 &=L_V(X)\bigl(L_V(X)+L_V(u)\bigr)=L_V(X)^2+L_V(u)L_V(X),
\end{align*}
which is again additive. Thus if $\dim_{\F_2}V=3$ and $S=c+V$,
then
\begin{equation}\label{eq:flatpoly}
 P_S(X,1)=L_V(X)+L_V(c)=X^8+a_4X^4+a_2X^2+a_1X+a_0 .
\end{equation}
The missing terms of degrees $7,6,5$ in~\eqref{eq:flatpoly}
give~\eqref{eq:aff4} by~\eqref{eq:roots}.

For the second code, write $x=c+u_1v_1+u_2v_2+u_3v_3$, where
$v_1,v_2,v_3$ form a binary basis of $V$ and each $u_i\in\F_2$.
For every nonnegative integer $j$ we have
$x^{2^j}=c^{2^j}+\sum_{i=1}^3u_iv_i^{2^j}$. Hence each of
$x,x^{1+\s},x^{1+2\s}$ has degree at most two in $u_1,u_2,u_3$.
Every monomial omits at least one variable. Summing over that
variable gives a factor of two, which is zero in $F$. This
proves~\eqref{eq:affS}. By Lemmas~\ref{lem:point4} and~\ref{lem:pointS},
the flat $S$ belongs to both designs with distinguished point $\infty$.
All its projective images are common blocks by \lem{lem:projective}.

For a given four-set $T$, take the distinguished point to $\infty$
as in~\eqref{eq:A}. Two maps with this property differ by an
affine map, which preserves affine $3$-flats. Thus each member
of $\A$ through $T$ is counted at exactly one distinguished point.
For $y=\sqrt t$, translate $A_y$ to a two-dimensional binary
subspace $V$. The $3$-spaces containing $V$ correspond to the
one-dimensional subspaces of $F/V$. Each such subspace contains
one nonzero element, giving $q/4-1$ choices. For $y\ne\sqrt t$,
the four points have nonzero sum by~\eqref{eq:A}. Translating
one to zero leaves three independent vectors, since the only
possible binary relation among three distinct nonzero vectors
would be that their sum is zero. They span exactly one $3$-space.
The index of $\A$ is therefore
\begin{equation}\label{eq:affineindex}
                \left(\frac q4-1\right)+(q-4)=\frac{5(q-4)}4 .
\end{equation}
Subtracting~\eqref{eq:affineindex} from the index in~\eqref{eq:main}
yields
\[
 \frac{q^2-10q+136}{24}-\frac{5(q-4)}4
            =\frac{q^2-40q+256}{24}=\frac{(q-8)(q-32)}{24}.
\]
This is positive for $m\ge7$, proving~\eqref{eq:rem}.
\end{proof}

\begin{corollary}\label{cor:bier}
For $\gcd(m,6)=1$, the $4$-$(q+1,8,35)$ design of
Bierbrauer~\cite[Th.~1]{Bier} is a subdesign of $\A$.
For $m=5$ it equals both $\D_4$ and $\D_\s$ in the projective model.
\end{corollary}
\begin{proof}
Bierbrauer~\cite[Lemma~4]{Bier} showed that the stabilizer of each
of his blocks in $\PGL(2,q)$ is elementary abelian of order eight.
A $2$-group acting on the odd number $q+1$ of points has a fixed
point. Move it to $\infty$. The stabilizer now lies in the affine
group, and its image in the multiplier group $F^*$ is trivial
because $|F^*|$ is odd. The finite orbits of this translation group
are affine $3$-flats of size eight. An invariant eight-set must
consist of one such orbit. When $q=32$,
\eqref{eq:main} and~\eqref{eq:affineindex} both give index $35$.
The inclusions are equalities by~\eqref{eq:incidence}.
\end{proof}

\subsection{Stabilizers of the remaining blocks}

\begin{proposition}\label{prop:orbits}
For $m\ge7$ the stabilizer in $\PGL(2,q)$ of each member of
$\R_\tau$ is trivial. In particular, $\R_\tau$ consists of
$(q-2)(q-8)(q-32)/40320$ orbits under $\PGL(2,q)$.
\end{proposition}
\begin{proof}
Move the distinguished point to $\infty$. The resulting eight-set
$S$ contains no four-subset of sum zero. Otherwise its two halves
would be parallel planes by the zero-sum cases of Sections~\ref{sec:quartic}
and~\ref{sec:sigma}, making $S$ a flat.
Every element of the stabilizer fixes $\infty$ by uniqueness, so it
has the form $x\mapsto ax+b$. A nonidentity translation would split
$S$ into four pairs of equal sum, contrary to the preceding observation.

If $a\ne1$, conjugation by a translation gives $x\mapsto ax$.
Its finite orbits have length $\ord(a)$ except for the fixed point
zero. As $\ord(a)>1$ is odd, it must divide seven and the fixed
point must belong to the transformed set. The set is thus
$\{0\}\cup c\langle a\rangle=c\F_8$ for some $c\ne0$, again a flat.
Thus every such orbit has size $|\PGL(2,q)|=(q+1)q(q-1)$.
Using~\eqref{eq:incidence} for the design in~\eqref{eq:rem}
gives the number of orbits as
\[
 \frac{|\R_\tau|}{|\PGL(2,q)|}
 =\frac{(q-8)(q-32)}{24}\,
  \frac{\binom{q+1}{4}}{\binom84(q+1)q(q-1)}
 =\frac{(q-2)(q-8)(q-32)}{40320}.
\]
\end{proof}

\begin{remark}
By Ding, Tang, and Tonchev~\cite[Th.~12]{DTT}, each of
$\D_4,\D_\s,\A$ and, when nonempty, $\R_4,\R_\s$ has binary
incidence rank $q$. Indeed, each family is invariant under
$\PGL(2,q)$ and has even block size. Thus the binary span of
its incidence vectors is the even-weight code of length $q+1$.
\end{remark}

\subsection{Nonisomorphism of the two designs}\label{sec:noniso}

For odd $m\ge7$ we first find a block in $\R_\s$ that no
projective transformation can take to an eight-set satisfying
\eqref{eq:aff4}. We then use the full automorphism groups,
determined below for all odd $m\ge5$, to rule out arbitrary
point permutations.

\Needspace{9\baselineskip}
\subsubsection{Choosing a block in the second design}

\begin{lemma}\label{lem:moore}
Let $m\ge7$. If $S\in\R_\s$ has distinguished point $\infty$, then $e_3(S)\ne0$.
\end{lemma}
\begin{proof}
Write $S=\{x_1,\ldots,x_8\}$ and $X=(x_1,\ldots,x_8)\in F^8$.
Powers of vectors are coordinatewise. Suppose that $e_3(S)=0$.
Equations~\eqref{eq:affS} and~\eqref{eq:odd} give
$p_1(S)=0$ and $p_3(S)=e_3(S)=0$. Consider the four rows
\begin{equation}\label{eq:fourrows}
                    X,\quad X^\s,\quad X^{\s^2},\quad X^{\s^3}.
\end{equation}
For $0\le i<j\le3$, their dot products are
\[
      X^{\s^i}\cdot X^{\s^j}
         =\left(\sum_{x\in S} x^{1+\s^{j-i}}\right)^{\s^i}.
\]
For $j-i=1,2,3$ the inner sums are $p_{1+\s}(S)$, $p_3(S)$ and
$p_{1+2\s}(S)$, respectively, by~\eqref{eq:frob}. They are zero
by our assumption and~\eqref{eq:affS}. Each row also has coordinate
sum $p_1(S)^{\s^i}=0$. Its dot product with itself is the square
of this sum, hence zero.

Adjoin the all-one row $\mathbf1$ to~\eqref{eq:fourrows}.
It is orthogonal to all four rows, and $\mathbf1\cdot\mathbf1=8=0$
in $F$. If $V$ is the $F$-span of these five rows, then
$V\subseteq V^\perp$ in the standard dot product on $F^8$. Hence
\begin{equation}\label{eq:orthbound}
                 2\dim_F V\le\dim_F V+\dim_F V^\perp=8 .
\end{equation}
On the other hand, put $\mathbf1$ first and add the first column
of the resulting matrix to each of its other columns. The first
row becomes $(1,0,\ldots,0)$. Using this row to clear the other
entries in the first column gives
\[
  \dim_F V=1+\rank\left((x_j+x_1)^{\s^i}\right)_
                     {\substack{0\le i\le3\\2\le j\le8}} .
\]
The binary span of the differences $x_j+x_1$ contains the eight
distinct points of $S+x_1$. If its dimension were at most three,
it would be exactly $S+x_1$. Then $S$ would be an affine $3$-flat,
contrary to $S\in\R_\s$. Thus four of the differences are
independent over $\F_2$. Their Moore minor is nonsingular
by~\eqref{eq:moore}, giving $\dim_F V=5$. This contradicts
\eqref{eq:orthbound}.
\end{proof}

\begin{lemma}\label{lem:switch}
For $m\ge7$ there exists an eight-set $S$ satisfying~\eqref{eq:affS} and
$e_3(S)e_5(S)\ne0$.
\end{lemma}
\begin{proof}
By \propn{prop:flats}, choose $S\in\R_\s$ and send its distinguished
point to $\infty$. Partition $S=A\cup B$ into four-sets and write
$h=\sum_{x\in B}x$. The proof of \propn{prop:orbits} gives $h\ne0$.
Replace $B$ by $B+h$. This preserves its sum and, for each
nonnegative integer $j$, changes its power sum of order $1+2^j$ by
\[
          h^{2^j}\sum_{x\in B}x+h\sum_{x\in B}x^{2^j}
                 =h^{2^j}h+hh^{2^j}=0 .
\]
If $A$ and $B+h$ intersect without being equal, their symmetric
difference contradicts \lem{lem:seven}. If $A=B+h$, then the
original $S$ contains two pairs of sum $h$, which is also impossible.
Thus $S'=A\cup(B+h)$ is an eight-set satisfying~\eqref{eq:affS}.

Taking $j=1,2$ above shows that $p_3$ and $p_5$ are unchanged.
In particular $e_3(S')=p_3(S')=p_3(S)=e_3(S)$ by~\eqref{eq:odd}.
Since $e_1(B)=h$, equation~\eqref{eq:fourtrans} gives
$e_1(B+h)=h$ and $e_2(B+h)=e_2(B)+h^2$. Thus
\begin{align*}
 e_2(S')&=e_2(A)+e_1(A)e_1(B+h)+e_2(B+h)\\
        &=e_2(A)+e_1(A)e_1(B)+e_2(B)+h^2=e_2(S)+h^2 .
\end{align*}
Subtracting the two instances of~\eqref{eq:odd} for $S'$ and
$S$, and using $p_5(S')=p_5(S)$, yields
\[
               e_5(S')+e_5(S)=h^2e_3(S)\ne0
\]
by \lem{lem:moore}. At least one of $S,S'$ has the required property.
\end{proof}

\Needspace{9\baselineskip}
\subsubsection{A projective invariant and the full automorphism groups}

Given $P_S=\sum_{i=0}^8 a_i X^iY^{8-i}$, define the binary sextic
\begin{equation}\label{eq:sextic}
             J_S=a_7X^6+a_5X^4Y^2+a_3X^2Y^4+a_1Y^6.
\end{equation}
In characteristic two we have
\[
          \left(\frac{\partial P_S}{\partial X},
                \frac{\partial P_S}{\partial Y}\right)=(YJ_S,XJ_S).
\]
The form $J_S$ is nonzero because $P_S$ is squarefree.
To see how~\eqref{eq:sextic} changes under a linear substitution,
put $X'=aX+bY$, $Y'=cX+dY$ with $ad-bc\ne0$. The chain rule
gives
\begin{align*}
 \left(\frac{\partial}{\partial X},\frac{\partial}{\partial Y}\right)
                  P_S(X',Y')
 &= J_S(X',Y')\bigl(aY'+cX',\,bY'+dX'\bigr)\\
 &= (ad-bc)J_S(X',Y') (Y,X),
\end{align*}
where the last equality uses characteristic two. A transformed
root polynomial may also be multiplied by a nonzero scalar.
Neither operation changes the multiplicities of the distinct
projective roots of the sextic over an algebraic closure.

\begin{theorem}\label{th:iso}
Let $q=2^m$ with $m\ge5$ odd. The designs $\D_4$ and $\D_\s$ have full automorphism group
$\G(2,q)$. They contain a common simple $4$-$(q+1,8,5(q-4)/4)$
design $\A$ consisting of the projective images of the affine
$3$-flats of $F$ over $\F_2$. For $m=5$ both designs equal $\A$.
For every odd $m\ge7$, the two designs are nonisomorphic, and the
codes $\C_4$ and $\C_\s$ are monomially inequivalent.
\end{theorem}
\begin{proof}
The common subdesign and the case $m=5$ follow from
\propn{prop:flats} and Corollary~\ref{cor:bier}.
To distinguish the families when $m\ge7$, first take any member of
$\D_4$ in the coordinates of \lem{lem:point4}.
For the eight finite points, the coefficients
$a_7,a_5,a_3,a_1$ in~\eqref{eq:sextic} equal $e_1,e_3,e_5,e_7$
by~\eqref{eq:roots}. Thus~\eqref{eq:aff4} gives
\[
                       J_S=Y^4(e_5X^2+e_7Y^2),
\]
which has a root of multiplicity at least four. On the other hand, in
the coordinates of \lem{lem:switch}, the selected member of $\D_\s$
has
\[
                  J_S=Y^2(e_3X^4+e_5X^2Y^2+e_7Y^4),
                  \qquad e_3e_5\ne0 .
\]
The quadratic in $X^2$ obtained at $Y=1$ has two distinct roots
over the algebraic closure. Each contributes a double root, and
$\infty$ is also a double root. This block cannot belong to
$\D_4$, so the labeled families are different.

Put $G=\G(2,q)$. We use the group-theoretic result of Baek and
Kim~\cite[Lemma~4.2]{BK}. For $q=2^m$ with $m\ge5$ odd, any
nonempty, noncomplete $G$-invariant design on $P$ of block size
between $2$ and $q-1$ has full automorphism group $G$. Moreover,
$G$ is self-normalizing in the symmetric group on $P$.
The hypotheses hold here by \lem{lem:projective} and
\thm{th:main}, since a complete family of eight-sets would also
have strength five. Thus both automorphism groups equal $G$,
including when $m=5$.

If a point permutation $\pi$ were an isomorphism from $\D_4$
to $\D_\s$, then
\[
   \pi G\pi^{-1}=\pi\operatorname{Aut}(\D_4)\pi^{-1}
                 =\operatorname{Aut}(\D_\s)=G .
\]
The self-normalizing property gives $\pi\in G$. In particular
$\pi(\D_4)=\D_4$, whereas an isomorphism must give
$\pi(\D_4)=\D_\s$. This contradicts the different root multiplicities
established above for $m\ge7$. A monomial equivalence
of codes induces a point permutation of their minimum supports.
The inequivalence of the codes follows.
\end{proof}

\begin{corollary}
For every odd $m\ge7$, the designs $\R_4$ and $\R_\s$
in~\eqref{eq:rem} are nonisomorphic.
\end{corollary}
\begin{proof}
They are different because the same subdesign $\A$ was removed
from both. By~\eqref{eq:rem}, each remaining design is nonempty. It is
incomplete because it omits $\A$. Field automorphisms preserve
binary affine flats and conjugate projective transformations to
projective transformations, so $\A$ and both differences are
$\G(2,q)$-invariant. Applying Baek and Kim~\cite[Lemma~4.2]{BK}
as in the proof of \thm{th:iso} shows that the two distinct
differences cannot be isomorphic.
\end{proof}

\section{The minimum distances of the dual codes}\label{sec:dual}

The number of minimum-weight words is the same for the two codes.
For $m\ge7$ their dual distances distinguish them without recourse
to the automorphism groups of the designs.

\begin{theorem}\label{th:dual}
For $m\ge5$ odd the dual codes have dimension nine, and
\[
 d(\C_4^\perp)=q-9,\qquad
 d(\C_\s^\perp)=
 \begin{cases}
 q-9,&\text{if }m=5,\\
 q-11,&\text{if }m\ge7 .
 \end{cases}
\]
\end{theorem}

We prove the zero bounds here. The construction attaining twelve
zeros, which is independent of the design arguments, is given in
the Appendix.

\begin{lemma}\label{lem:ten}
For either exponent there is a nonzero word in the row space of
$H_\tau$ having at least ten zero coordinates.
\end{lemma}
\begin{proof}
Choose $t\notin\{0,1\}$ such that
$w=t+1/t+1/(t+1)\notin\{0,1\}$. Since $1/t+1/(t+1)=1/(t^2+t)$, the equations
$w=0$ and $w=1$ give $t^3+t^2+1=0$ and $t^3+t+1=0$,
respectively. Thus at most six of the $q-2$ possible choices
are excluded. Let
\[
          E=\{t,t+1,1/t,1/t+1,1/(t+1),1/(t+1)+1\}.
\]
The pairs $\{t,t+1\}$, $\{1/t,1/t+1\}$ and
$\{1/(t+1),1/(t+1)+1\}$ are disjoint. Indeed, an intersection
would force one of $t=0$, $t=1$ or $t^2+t+1=0$, all of which
are excluded. Also $E$ is closed under inversion because
$(1/t+1)^{-1}=1/(t+1)+1$.
Modulo the binary subspace $\{0,1\}$ the three pairs give three
distinct classes. By the definition of $w$, the class of $w$ is
their sum. This fourth class is distinct from the first three,
and the four classes have sum zero. They form an affine plane
in the quotient. Its inverse image $S=E\cup\{w,w+1\}$ is
therefore an affine $3$-flat.

Both $S$ and $S^{-1}=\{x^{-1}:x\in S\}$ belong to $\A$.
Since $E=E^{-1}$, an extra common point would require $w^2=1$,
$(w+1)^2=1$ or $w(w+1)=1$. The first two contradict $w\notin\{0,1\}$,
and the last would give $w^2+w+1=0$. Hence $S\cap S^{-1}=E$ and
$|S\cup S^{-1}|=8+8-6=10$.
By \propn{prop:flats} and~\eqref{eq:dependent}, the two distinct
supports give two independent column relations on the union.
Consequently
\[
 \rank H_\tau[S\cup S^{-1}]\le10-2=8<9=\rank H_\tau .
\]
There is a nontrivial combination of the nine rows that is zero
on all ten positions. The same combination on the full matrix
is nonzero because the rows are independent.
\end{proof}

\begin{lemma}\label{lem:twelve}
Every nonzero word in the row space of $H_\s$ has at most twelve
zero coordinates.
\end{lemma}
\begin{proof}
By~\eqref{eq:action} we may send a nonzero coordinate to
$\infty$ without changing the number of zeros. By~\eqref{eq:columns}
the finite coordinates have the form $f(x,x^\s)$, where
$f\in F[X,Y]$ has degree at most two in each variable. We count
the roots contributed by its irreducible factors.

Let $g$ be an irreducible factor with $\deg_X g=a>0$ and
$\deg_Y g=b>0$. Write $g^{[\s]}$ for the polynomial obtained by
raising every coefficient to the power $\s$ and put
$T(g)(X,Y)=g^{[\s]}(Y,X^2)$. By~\eqref{eq:frob},
\begin{equation}\label{eq:twist}
        T(g)(x,x^\s)=g(x,x^\s)^\s,\qquad T^2(g)=g^2 .
\end{equation}
In fact, applying $T$ twice squares each coefficient and replaces
$X,Y$ by $X^2,Y^2$. Thus each point of the form $(x,x^\s)$ at
which $g$ is zero is a common zero of $g$ and $T(g)$.

We claim that $g$ and $T(g)$ are coprime. Otherwise irreducibility
gives $T(g)=Lg$. The bidegrees of $g$ and $T(g)$ are $(a,b)$
and $(2b,a)$, respectively. They cannot be equal for $a,b>0$,
so $L$ is nonconstant. Applying $T$ to $T(g)=Lg$ and
using~\eqref{eq:twist} gives
\[
           g^2=T(L)T(g)=T(L)Lg,\qquad g=T(L)L .
\]
Both factors on the right are nonconstant, a contradiction.

By the resultant criterion and the Sylvester determinant formula
of Cox, Little, and O'Shea~\cite[Ch.~3, Sec.~6]{CLO},
$\operatorname{Res}_Y(g,T(g))$ is a nonzero polynomial in $X$.
It belongs to the ideal generated by $g$ and $T(g)$, so every
$x$ just counted is a root of this polynomial. In the determinant
there are $a$ copies of the coefficient list of $g$ and $b$ copies
of that of $T(g)$, because their degrees in $Y$ are $b$ and $a$.
The degrees of those coefficients in $X$ are at most $a$ and
$2b$, respectively. Hence
\begin{equation}\label{eq:resdeg}
        \deg_X\operatorname{Res}_Y(g,T(g))
                       \le a\cdot a+b\cdot2b=a^2+2b^2 .
\end{equation}
For a factor involving only one variable, the number of roots
on $(x,x^\s)$ is at most its degree, since $x\mapsto x^\s$
permutes $F$. The same bound $a^2+2b^2$ therefore applies with
$a=0$ or $b=0$. Writing $(a_i,b_i)$ for the bidegrees of the
factors of $f$, we obtain from~\eqref{eq:resdeg}
\[
 |\{x\in F:f(x,x^\s)=0\}|
 \le\sum_i(a_i^2+2b_i^2)
 \le \left(\sum_i a_i\right)^2+2\left(\sum_i b_i\right)^2
 \le 2^2+2\cdot2^2=12 .
\]
\end{proof}

\begin{proof}[Proof of \thm{th:dual}]
By \lem{lem:projective}, the dual of $\C_\tau$ is monomially
equivalent to the row space of $H_\tau$, of dimension nine.
The weight of a row combination is $q+1$ minus its number of
zero coordinates. For $\tau=4$, a nonzero homogeneous form of
degree ten has at most ten projective roots. By \lem{lem:ten}
this bound is attained. Thus $d(\C_4^\perp)=(q+1)-10=q-9$.
When $m=5$, multiplying the exponents $1,7,8,9$ by $4$ gives
$4,-5,-1,3$ modulo $33$. Hence $4T_8=T_4$. Since
$\gcd(4,33)=1$, the multiplier induces a coordinate permutation
and the two dual distances agree. For $m\ge7$, \lem{lem:twelve}
gives at most twelve zero positions and \propn{prop:attain}
in the Appendix gives a word attaining twelve. Consequently
$d(\C_\s^\perp)=(q+1)-12=q-11$.
\end{proof}

\section{Examples and computational verification}\label{sec:examples}

We verify the four-point counts directly from the columns
in~\eqref{eq:columns}. For a four-set $\{\infty,0,1,t\}$,
permuting the points and sending the first three back to
$\infty,0,1$ gives the six possible values of the cross-ratio
\[
             t,\quad t+1,\quad \frac1t,\quad \frac1{t+1},\quad
                     \frac{t}{t+1},\quad \frac{t+1}{t}.
\]
They are generated by $t\mapsto t+1$ and $t\mapsto1/t$.
The Frobenius map adds $t\mapsto t^2$. Hence \lem{lem:projective}
allows one representative from each orbit under these three maps.

For each representative the program
\texttt{verify\_octads.cpp} enumerates the blocks separately for
each matrix $H_\tau$. After two more points are chosen, the six
columns span a six-dimensional space. Two further columns complete
a block precisely when their images in the three-dimensional quotient
are proportional. Indeed, by \lem{lem:seven} neither image
is zero, and the rank of the eight columns is six plus the
dimension spanned by the two images. This rank is seven exactly
when the two images are proportional, as required by~\eqref{eq:dependent}.
Ordering the four additional points avoids repeated counts. The
program checks every output by a second rank computation on the
original eight columns. For each $q$ the last column of
Table~\ref{tab:examples} follows by substituting $v=q+1$, $k=8$
and $t=4$ into~\eqref{eq:incidence}.

\begin{table}[htbp]
\centering
\caption{Four-point counts for the two designs. Orbits are taken under
$\G(2,q)$. Common blocks are counted through each four-subset.}\label{tab:examples}
\smallskip
\small
\setlength{\tabcolsep}{7pt}
\begin{tabular}{rrrrrr}
\toprule
$q$ & $\s$ & Orbits & $\lambda_4$ & Common blocks & $|\D_\tau|$\\
\midrule
32  & 8  & 1  & 35 & 35 & $20\,460$\\
128 & 16 & 3  & 635 & 155 & $99\,870\,768$\\
512 & 32 & 11 & $10\,715$ & 635 & $436\,577\,446\,080$\\
\bottomrule
\end{tabular}
\end{table}

\begin{example}\label{ex:128}
Take $F=\F_2[\alpha]$ with $\alpha^7+\alpha+1=0$.
The defining sets modulo $129$ are
\[
 T_4=\{0,\pm1,\pm3,\pm4,\pm5\},\qquad
 T_{16}=\{0,\pm1,\pm15,\pm16,\pm17\}.
\]
By~\eqref{eq:dim} the two codes have dimension $129-9=120$.
For $\C_4$ the contributions in~\eqref{eq:count4} give
\[
     \left(\frac{128}4-1\right)+\frac{128^2+32}{24}
            -4\,\frac{128-8}{6}=31+684-80=635 .
\]
For $\C_{16}$ the three contributions in~\eqref{eq:countS} give
\[
     31+4\cdot31+4\cdot2\cdot20\cdot(4-1)=31+124+480=635 .
\]
Thus both $[129,120,8]_{128}$ codes support simple $4$-$(129,8,635)$
designs. By \lem{lem:seven} and~\eqref{eq:incidence}, the number
of words of weight eight in each code is
\[
        A_8=127\cdot635\,\frac{\binom{129}{4}}{\binom84}
           =127\cdot99\,870\,768=12\,683\,587\,536 .
\]
Equations~\eqref{eq:affineindex} and~\eqref{eq:rem} give indices
$155$ and $480$ for the common affine subdesign and the remaining
blocks, respectively. In the projective labeling the set
\[
 \{\infty,0,1,\alpha,\alpha+1,\alpha^3,\alpha^3+1,\alpha^3+\alpha\}
\]
has column rank seven for $H_{16}$ and eight for $H_4$.
Thus~\eqref{eq:dependent} places it in $\D_{16}\setminus\D_4$.
The two dual distances are $119$ and $117$ for the exponents
$4$ and $16$, respectively.
\end{example}

The same example illustrates why the sum over distinguished points
is needed. Retain only blocks whose distinguished point is $\infty$.
For $t=\alpha,\alpha^3+\alpha^2,\alpha^4+\alpha^3$, respectively,
the numbers of these blocks through $\{0,1,t\}$ are $130,125,126$
for $\D_4$ and $127,127,127$ for $\D_{16}$. The latter number
agrees with the index $(128^2-10\cdot128+136)/120=127$ of the
$3$-design in \secno{sec:related}. To obtain the first three counts,
choose the fourth point $u$, compute $a,b,c$ for
$A=\{0,1,t,u\}$, and count the fibers of size four of
\[
              X^4+aX^3+(b+a^2)X^2+(c+a^3)X
\]
disjoint from $A$. By~\eqref{eq:comp}, each such fiber is a
completion of $A$. Each block through the fixed triple is counted
once for each of its five other points. Dividing the sum over
$u$ by five therefore gives the count through the triple. Thus the fixed-point family for $\D_4$
in this example is not a $3$-design, even though the entire
projective family is a $4$-design.

\begin{example}\label{ex:intersection}
By \propn{prop:flats}, the common blocks in Table~\ref{tab:examples}
are exactly the members of $\A$ for the three fields tested. This equality fails whenever
$15\mid m$. To see this, take the root set $V$ of $Z^8+Z^3+1$
in $\F_{2^{15}}\subseteq F$ and put $S=\{1/v:v\in V\}$.
Repeated squaring modulo $Z^8+Z^3+1$ gives
\[
 Z^{2^{15}}\equiv Z,\qquad
 Z^{256}\equiv Z^7+Z^4+Z^3+Z,\qquad
 Z^{256}(1+Z^2+Z^4)\equiv1 .
\]
Thus $V$ has eight distinct nonzero elements and satisfies
\eqref{eq:aff4}, so $S\in\D_4$. On this subfield $\s$ acts as
the $256$th power, since $(m+1)/2\equiv8\pmod{15}$.
The root polynomial of $S$ is $X^8+X^5+1$, so $p_1(S)=0$
and $e_3(S)=1$. For $V$, all the coefficients $e_j(V)$ with $1\le j\le7$
are zero except $e_5(V)=1$. Applying~\eqref{eq:newton} gives
$p_1(V)=p_3(V)=0$ and
$p_7(V)=e_5(V)p_2(V)=p_1(V)^2=0$.
For $x=1/v$ we have $x^\s=1+v^2+v^4$, whence
\begin{align*}
 p_{1+\s}(S)&=\sum_{v\in V}(1/v+v+v^3)=0,\\
 p_{1+2\s}(S)&=\sum_{v\in V}(1/v+v^3+v^7)=0 .
\end{align*}
It follows that $S\in\D_\s$ with distinguished point $\infty$.
If $S$ belonged to $\A$, uniqueness of this point would force
$S$ itself to be an affine $3$-flat, contrary to~\eqref{eq:flatpoly} since $e_3(S)=1$.
\end{example}

\section{Conclusion}\label{sec:conclusion}

For odd $m\ge5$ we constructed two families of
$[q+1,q-8,8]_q$ cyclic codes. By \thm{th:main}, the distinct
supports of weight eight form simple $4$-designs of index
$(q^2-10q+136)/24$. By \thm{th:iso}, the two designs coincide
when $m=5$ and are nonisomorphic when $m\ge7$. In the latter case
their dual distances are $q-9$ and $q-11$ by \thm{th:dual}, and
removing the common affine subdesign leaves two nonisomorphic
$4$-designs of index $(q-8)(q-32)/24$.

Two questions arise from the construction. Suppose that $2\le j\le(m-1)/2$ and $\gcd(j,m)=1$.
For which $\tau=2^j$ do the weight-eight supports of the cyclic
code defined by~\eqref{eq:T} and~\eqref{eq:C} form a $4$-design? It suffices to consider one of $j$ and $m-j$,
since $2^{m-j}T_{2^j}=T_{2^{m-j}}$ modulo $q+1$.
For the two exponents
considered here, which $\PGL(2,q)$-orbits outside $\A$ occur in
both designs? Example~\ref{ex:intersection} shows that the second
question depends on the extension degree.

\Needspace{12\baselineskip}
\appendix[Attaining twelve zeros for the second dual]
\makeatletter\renewcommand{\p@subsection}{}\makeatother
\phantomsection\pdfbookmark[1]{Appendix. Attaining twelve zeros for the second dual}{appendix}
\setcounter{subsection}{0}
\renewcommand{\theHsubsection}{app.\arabic{subsection}}

\begin{proposition}\label{prop:attain}
For every odd $m\ge7$, the row space of $H_\s$ contains a nonzero
word with twelve zero coordinates.
\end{proposition}

By \lem{lem:twelve}, it suffices to construct a nonzero word with
at least twelve zeros. We first prescribe eight zeros on a binary
subspace. We then choose a coefficient so that four more coordinates
are zero. For $7\le m\le17$ we give the coefficient explicitly.
For $m\ge19$ we prove its existence by counting solutions of a
linear equation over $\F_2$.

\subsection{A family of words with eight prescribed zeros}

Let $S$ be a three-dimensional $\F_2$-subspace of $F$. There
exist unique $A,B,C\in F$ such that $S$ is the kernel in $F$ of
\begin{equation}\label{eq:Lin}
        L(X)=X^{2\s}+AX^2+BX^\s+CX .
\end{equation}
Indeed, for a binary basis $x_1,x_2,x_3$ of $S$, the equations
$L(x_i)=0$ are equivalent to
\[
 \begin{pmatrix}
 x_1&x_1^\s&x_1^2\\
 x_2&x_2^\s&x_2^2\\
 x_3&x_3^\s&x_3^2
 \end{pmatrix}
 \begin{pmatrix}C\\B\\A\end{pmatrix}
 =
 \begin{pmatrix}x_1^{2\s}\\x_2^{2\s}\\x_3^{2\s}\end{pmatrix}.
\]
Since $x^{\s^2}=x^2$ on $F$, the coefficient matrix is nonsingular
by \lem{lem:moorecriterion}. The map $L$ is binary linear, so
$S\subseteq\ker L$. A root outside $S$ would give four independent
roots. The four-column Moore matrix on these roots would then
annihilate $(C,B,A,1)^{\mathsf T}$, contradicting the same lemma.
Also $C\ne0$, since the three columns with exponents $\s,2,2\s$
are obtained by applying the $\s$th power map to the displayed
matrix and are therefore independent.

Suppose $A\ne0$. For $t\in F$ define
\begin{equation}\label{eq:G}
       U(X)=AX^2+CX,\qquad
       G_t(X)=(U(X)+t)L(X)+A^2L(X)^\s.
\end{equation}
To see why the second term in $G_t$ is needed, use~\eqref{eq:Lin}
and $x^{\s^2}=x^2$ to obtain, for $x\in F$,
\begin{align*}
 U(x)L(x)&=U(x)(x^{2\s}+Bx^\s)+A^2x^4+C^2x^2,\\
 A^2L(x)^\s&=A^2(x^4+A^\s x^{2\s}+B^\s x^2+C^\s x^\s).
\end{align*}
The two terms $A^2x^4$ cancel in~\eqref{eq:G}. Thus all the
remaining exponents are of the form $i+j\s$ with $0\le i,j\le2$.
By~\eqref{eq:forms} these values give the finite coordinates of a
word in the row space of $H_\s$. Its coordinate at $\infty$ is the
coefficient $A$ of $x^{2+2\s}$, so the word is nonzero. By
\eqref{eq:G} it is zero on $S$. For $x\notin S$, we may divide by
$L(x)$ to get
\begin{equation}\label{eq:ap-t}
       G_t(x)=0\quad\Longleftrightarrow\quad
       t=U(x)+A^2L(x)^{\s-1}.
\end{equation}
Hence it suffices to find one value on the right of~\eqref{eq:ap-t}
that occurs four times outside $S$.

\subsection{The cases \texorpdfstring{$7\le m\le17$}{7 through 17}}

Represent $\sum_i b_iZ^i\in\F_2[Z]$ by the integer
$\sum_i b_i2^i$, with $b_i\in\{0,1\}$. In each row of
Table~\ref{tab:12} take the quotient by the indicated polynomial.
The subspace $S$ is spanned over $\F_2$ by the three elements encoded
by $1,2,r$. For instance, in the first row the modulus is
$Z^7+Z+1$ and the basis is $1,Z,Z^5$ modulo this polynomial.

\begin{table}[htbp]
\centering
\caption{Coefficients in~\eqref{eq:Lin} and~\eqref{eq:G} giving
twelve zero coordinates. The last column lists the zeros outside $S$.}
\label{tab:12}
\smallskip
\footnotesize
\setlength{\tabcolsep}{5pt}
\begin{tabular}{rrrrrrrl}
\toprule
$m$ & modulus & $r$ & $A$ & $B$ & $C$ & $t$ & four further zeros\\
\midrule
7 & 131 &32&97&61&93&66& $10,20,97,115$\\
9 & 529 &4&283&156&390&57& $17,31,172,203$\\
11&2053&4&972&394&583&41& $163,640,678,1241$\\
13&8219&4&4156&2848&6941&11& $453,3301,5919,7672$\\
15&32771&4&25390&25791&1936&36& $9848,14110,24600,27186$\\
17&131081&4&99029&4050&101638&47& $21277,30164,39888,95023$\\
\bottomrule
\end{tabular}
\end{table}

To obtain a row, solve the three equations for $C,B,A$ above and
tabulate the right-hand side of~\eqref{eq:ap-t} for $x\in F\setminus S$.
A value with four preimages gives $t$ and the four entries in the
last column. To verify a row, successive multiplication by $Z$ starting
at $1$ gives $q-1$ distinct nonzero residues before returning to $1$.
Thus every nonzero residue is a unit and the quotient is a field.
Substitution in~\eqref{eq:Lin} gives zero on the three basis elements.
Substitution of the four distinct elements in the last column
in~\eqref{eq:ap-t} gives the same $t$, and none belongs to $S$.
The program \texttt{verify\_octads.cpp} also checks all the values
of $G_t$ directly.

\subsection{Normalizing the coefficient of the square term}

For the remainder of the proof assume $m\ge19$. Write
$\rho=2^{(m-1)/2}$. Then $\s=2\rho$ and $\s\rho=q$, so the
$\rho$th and $\s$th power maps are inverse on $F$.
Let $\mathcal S$ be the collection of spaces $S$ for which $A=1$
in~\eqref{eq:Lin}, and put $N=|\mathcal S|$. We claim that
\begin{equation}\label{eq:NS}
 N\ge\frac{1}{q-1}
   \left(\frac{(q-1)(q-2)(q-4)}{168}-q^2\right)
   \ge\frac{q^2}{180}.
\end{equation}
There are $(q-1)(q-2)(q-4)$ ordered independent triples in $F$
over $\F_2$ and $(8-1)(8-2)(8-4)=168$ ordered bases of each space.
At most $q^2$ spaces have $A=0$, since then $B,C$ determine $L$
and hence $S$. For $\mu\in F^*$ the polynomial for $\mu S$ is
\[
 \mu^{2\s} L(X/\mu)
 =X^{2\s}+\mu^{2\s-2}AX^2+\mu^\s BX^\s+\mu^{2\s-1}CX .
\]
As $\gcd(2\s-2,q-1)=1$, each space with $A\ne0$ has $q-1$
distinct scalar multiples, exactly one with coefficient $1$.
This proves the first inequality in~\eqref{eq:NS}. For the second,
subtract $q^2/180$ from the middle expression to get
\[
 \frac{q^2}{2520}-\frac{q}{28}+\frac{1}{21}-\frac{q^2}{q-1}
 >\frac{q^2}{2520}-3q>0 ,
\]
where the last inequality follows from $q\ge2^{19}$.

Fix $S\in\mathcal S$. Put $D=B+C^\s$.
With $A=1$, equations~\eqref{eq:Lin} and~\eqref{eq:G} give
\begin{equation}\label{eq:ap-LU}
          U(x)=x^2+Cx,\qquad L(x)=U(x)+U(x)^\s+D x^\s .
\end{equation}
If $D=0$, then $L(x)=0$ would imply $U(x)\in\F_2$. Each of
$U(x)=0$ and $U(x)=1$ has at most two roots, contradicting
$|\ker L|=8$. Since $CD\ne0$, we may put
\begin{equation}\label{eq:eh}
      a=D^{-2},\qquad h=C^\s/D,\qquad
      e=a/h^{\s+2},\qquad R(v)=a v^2+h v .
\end{equation}
These choices give
\begin{equation}\label{eq:ap-R}
         R(D x^\s)=D^{-2}D^2x^{2\s}+(C^\s/D)D x^\s=U(x)^\s .
\end{equation}
The pair $(e,h)$ determines $S$. Indeed, \eqref{eq:eh} yields
$a=e h^{\s+2}$, $D=a^{-1/2}$, $C=(hD)^\rho$ and $B=D+C^\s$.
We then recover $S$ as the kernel of~\eqref{eq:Lin}.

\subsection{Reduction to a binary linear equation}

For $x\notin S$, equations~\eqref{eq:ap-t} and~\eqref{eq:frob}
with $A=1$ give
\begin{equation}\label{eq:ap-extra}
 G_t(x)=0\quad\Longleftrightarrow\quad
 U(x)+t=L(x)^{\s-1}\quad\Longleftrightarrow\quad
 (U(x)+t)^{\s+1}=L(x).
\end{equation}
Adding $U(x)^\s+t^\s+U(x)+t+1$ to both sides of the last equality
and substituting~\eqref{eq:ap-LU} give
\begin{equation}\label{eq:Wdual}
 (U(x)+t+1)^{\s+1}=W,\qquad W=D x^\s+\nu,\qquad \nu=t+t^\s+1 .
\end{equation}
We shall obtain four solutions with $W\ne0$, which is sufficient.
Since $2-\s\equiv\s(\s-1)\pmod{q-1}$, raising both sides
of~\eqref{eq:Wdual} to the power $2-\s$ is reversible for $W\ne0$.
By~\eqref{eq:ap-R} and the additivity of $R$ we get
\begin{align*}
 W^{2-\s}&=U(x)^\s+t^\s+1=R(W+\nu)+t^\s+1\\
          &=aW^2+hW+C_t,\qquad C_t=R(\nu)+t^\s+1 .
\end{align*}
Divide by $W^2$ and set $W^{-1}=h^{\s+1}z$. Then
\[
 (W^{-1})^\s=a+hW^{-1}+C_t(W^{-1})^2
 \quad\Longleftrightarrow\quad
 h^{\s+2}z^\s=a+h^{\s+2}z+C_t h^{2\s+2}z^2 .
\]
Dividing by $h^{\s+2}$ and using~\eqref{eq:eh} reduces this to
\begin{equation}\label{eq:fourroots}
                  z^\s+z+s z^2=e,\qquad s=h^\s C_t .
\end{equation}
Since $e\ne0$, every solution has $z\ne0$. Distinct solutions give
distinct $x$ via $W=(h^{\s+1}z)^{-1}$ and $x=((W+\nu)/D)^\rho$.
Reversing the computation gives $(U(x)+t)^{\s+1}=L(x)$.
If $x\in S$, this would force $t=U(x)$. Thus, for $t\notin U(S)$,
every solution gives a zero of $G_t$ outside $S$ by~\eqref{eq:ap-extra}.

We now determine the admissible $s$ in~\eqref{eq:fourroots}.
Put $w=t^\s$, so $t=w^\rho$. Substituting $\nu=w+w^\rho+1$ into
$C_t$ above gives
\[
 s=h^\s\bigl(R(1)+1\bigr)+h^\s\bigl(R(w+w^\rho)+w\bigr).
\]
Define $s_0=h^\s(R(1)+1)$ and the binary linear map
$P_0(w)=R(w+w^\rho)+w$. As $w$ ranges over $F$, the resulting
set of values of $s$ and the kernel of $P_0$ are
\begin{equation}\label{eq:coset}
 \mathcal K_S=s_0+h^\s\im P_0,\qquad
 \ker P_0=\{U(x)^\s:x\in S\}.
\end{equation}
To prove the kernel formula, take $x\in S$ and put $w=U(x)^\s$.
By~\eqref{eq:ap-LU}, $w+w^\rho=D x^\s$. Thus
$P_0(w)=R(Dx^\s)+w=0$ by~\eqref{eq:ap-R}.
Conversely, if $P_0(w)=0$, choose the unique $x$ with
$Dx^\s=w+w^\rho$. Equation~\eqref{eq:ap-R} yields $U(x)^\s=w$,
so~\eqref{eq:ap-LU} gives $L(x)=w^\rho+w+Dx^\s=0$.

If $x\in S$ and $U(x)=0$, then~\eqref{eq:ap-LU} gives $Dx^\s=0$, so
$x=0$. Consequently $U$ is injective on $S$ and
$|\ker P_0|=8$. By~\eqref{eq:coset}, $\mathcal K_S$ has size $q/8$.
Moreover, $s=s_0$ if and only if $t^\s\in\ker P_0$, or equivalently
$t\in U(S)$. It remains to find $S\in\mathcal S$ and
$s\in\mathcal K_S\setminus\{s_0\}$ giving four solutions
of~\eqref{eq:fourroots}.

\Needspace{9\baselineskip}
\subsection{Counting the admissible coefficients by characters}

Write $\chi(x)=(-1)^{\Tr(x)}$. For $s\in F$ let
\[
                 V_s=\{v\in F^*:v^{\s-1}+v=s\},\qquad
                 I=\{s\in F:|V_s|=3\}.
\]
To derive this condition on $v$, use trace invariance under
Frobenius powers as in \lem{lem:trace}. For $v,z\in F$,
\[
 \Tr\bigl(v(z^\s+z+sz^2)\bigr)
 =\Tr\bigl(z(v^\rho+v+(sv)^{1/2})\bigr).
\]
Thus the map on the left of~\eqref{eq:fourroots} has trace adjoint
$v\mapsto v^\rho+v+(sv)^{1/2}$. Squaring the equation for its
kernel gives $v^\s+v^2+sv=0$, whose solution set is $\{0\}\cup V_s$.
By \lem{lem:moorecriterion} applied to $z,z^\s,z^{\s^2}=z^2$,
the original kernel has dimension at most two. Since the trace pairing
is nondegenerate, the adjoint has the same rank as the original map.
Hence $|V_s|\in\{0,1,3\}$.

We count ordered pairs of distinct nonzero elements of the same
$V_s$. Write them as $v,rv$ with $r\notin\{0,1\}$. Equating
$v^{\s-1}+v$ and $(rv)^{\s-1}+rv$ gives
\[
                v^{\s-2}=\frac{1+r}{1+r^{\s-1}}.
\]
The denominator is nonzero since $\gcd(\s-1,q-1)=1$.
As $\gcd((m-1)/2,m)=1$, we have $\gcd(\s-2,q-1)
=\gcd(2(\rho-1),q-1)=1$. There is exactly one $v$ for each $r$,
and each $s\in I$ accounts for six ordered pairs. Hence
\begin{equation}\label{eq:ap-J}
                          J=|I|=(q-2)/6.
\end{equation}

Let $\mathbf1_I$ be the indicator function of $I$.
For $e\in F$ define
\begin{equation}\label{eq:ap-indicator}
 f_e(s)=\mathbf1_I(s)\left(1+\sum_{v\in V_s}\chi(ev)\right)
 =\begin{cases}
 4,&\text{if \eqref{eq:fourroots} has four solutions},\\
 0,&\text{otherwise}.
 \end{cases}
\end{equation}
Indeed, four solutions require a kernel of size four, so $s\in I$.
For $s\in I$, the image of the original map is the orthogonal
complement of the adjoint kernel $\{0\}\cup V_s$. Thus $e$ is
in the image exactly when the character $v\mapsto\chi(ev)$ is
trivial on that kernel. By \lem{lem:trace}, the sum over the kernel
is then four and is zero otherwise.

\subsection{A multiplicity bound}

Let $Y_S=(h^\s\im P_0)^\perp$. By~\eqref{eq:coset}, $|Y_S|=8$.
We will need a bound on how often a given pair $(e,y)$ occurs as
$S$ ranges over $\mathcal S$.

\begin{lemma}\label{lem:ap-multiplicity}
For fixed $e\in F$ and $y\in F^*$, at most two spaces
$S\in\mathcal S$ have parameter $e$ in~\eqref{eq:eh} and satisfy
$y\in Y_S$.
\end{lemma}
\begin{proof}
Put $\ell=yh^\s$. Since $2\rho=\s$, the expression for $P_0$
in~\eqref{eq:coset} gives
\[
 P_0(w)=a(w^2+w^\s)+h(w+w^\rho)+w .
\]
By \lem{lem:trace}, rewriting $\Tr(\ell P_0(w))$ as the trace of a
multiple of $w$ shows that $y\in Y_S$ is equivalent to
\[
     (\ell a)^{1/2}+(\ell a)^\rho+\ell h+(\ell h)^\s+\ell=0 .
\]
Using $\ell=yh^\s$ and $a=e h^{\s+2}$, divide by $h^\s$. The five
terms give, in order,
\[
     (ye)^{1/2}h+(ye)^\rho h^2+yh+y^\s h^2+y=0 .
\]
Here $h^{\s^2}=h^2$ and $h^{\s\rho}=h$. Since
$((ye)^{1/2})^\s=(ye)^\rho$, we obtain
\begin{equation}\label{eq:mh}
              Mh+M^\s h^2+y=0,\qquad M=(ye)^{1/2}+y .
\end{equation}
Since $y\ne0$, the polynomial in~\eqref{eq:mh} has nonzero
constant term. Thus there are at most two choices of $h$. Each pair $(e,h)$ determines at most one $S$
by~\eqref{eq:eh}.
\end{proof}

\subsection{Averaging over the subspaces}

For $e,y\in F$ put
\[
 B(y)=\sum_{s\in I}\chi(ys),\qquad
 H(e,y)=\sum_{s\in I}\sum_{v\in V_s}\chi(ev+ys).
\]
We shall use the second moments
\begin{equation}\label{eq:parseval}
 \sum_{y\in F}|B(y)|^2=qJ,\quad
 \sum_{e,y\in F}|H(e,y)|^2=3q^2J,\quad
 \sum_{e\in F}|H(e,0)|^2=3qJ .
\end{equation}
For the first, expand the square and use \lem{lem:trace} to obtain
\[
 \sum_{s,s'\in I}\sum_{y\in F}\chi(y(s+s'))=\sum_{s\in I}q=qJ.
\]
For the second, the sums over $e$ and $y$ require $v=v'$ and $s=s'$,
respectively. Each of the $3J$ pairs $(s,v)$ contributes $q^2$.
For the third, $v=v'$ already forces $s=s'$ because the sets
$V_s$ are disjoint, so there are $3J$ contributions of $q$.

By~\eqref{eq:coset}, $s\in\mathcal K_S$ exactly when
$s+s_0\in Y_S^\perp$. It follows from \lem{lem:trace} that
\[
 8\mathbf1_{\mathcal K_S}(s)=\sum_{y\in Y_S}\chi(y(s+s_0)).
\]
Multiply by $f_e(s)$ and sum over $s\in F$. Using
\eqref{eq:ap-indicator} and $B(0)=J$ gives
\begin{equation}\label{eq:average}
 8\sum_{s\in\mathcal K_S} f_e(s)=J+
   \sum_{y\in Y_S\setminus\{0\}}\chi(ys_0)B(y)
       +\sum_{y\in Y_S}\chi(ys_0)H(e,y) .
\end{equation}
Here $e=e(S)$, $s_0$ and $Y_S$ depend on $S$.

We sum~\eqref{eq:average} over all $N$ spaces. In the first
character sum there are $7N$ terms. For each nonzero $y$ there are
at most $2q$ choices of $S$, by summing \lem{lem:ap-multiplicity}
over $e\in F$. Hence Cauchy--Schwarz and~\eqref{eq:parseval} yield
\begin{align*}
 \left|\sum_{S\in\mathcal S}\sum_{y\in Y_S\setminus\{0\}}
                 \chi(ys_0)B(y)\right|^2
 &\le 7N\cdot 2q\sum_{y\in F}|B(y)|^2
 =14Nq^2J .
\end{align*}
In the second sum there are $8N$ terms. For $y\ne0$ the multiplicity
of $(e,y)$ is at most two. For $y=0$ there are at most $q$ choices
of $h$, and each pair $(e,h)$ gives at most one $S$. Applying
Cauchy--Schwarz and~\eqref{eq:parseval} once more gives
\begin{align*}
 &\left|\sum_{S\in\mathcal S}\sum_{y\in Y_S}
                 \chi(ys_0)H(e(S),y)\right|^2\\
 &\qquad\le 8N\left(2\sum_{e,y\in F}|H(e,y)|^2
                  +q\sum_{e\in F}|H(e,0)|^2\right)\\
 &\qquad=8N(6q^2J+3q^2J)=72Nq^2J .
\end{align*}
Substituting the two bounds into the sum of~\eqref{eq:average}
and using $\sqrt{14}+\sqrt{72}<13$, we obtain
\begin{equation}\label{eq:ap-total}
  8\sum_{S\in\mathcal S}\sum_{s\in\mathcal K_S} f_{e(S)}(s)
        \ge NJ-13q\sqrt{NJ}.
\end{equation}
By~\eqref{eq:NS} and~\eqref{eq:ap-J}, we have $N\ge q^2/180$
and $J\ge q/7$. Since $q\ge2^{19}$, these bounds give
\[
 \frac{\sqrt{NJ}}q\ge\sqrt{\frac q{1260}}>20,\qquad
 NJ-13q\sqrt{NJ}>\frac7{20}NJ\ge\frac{qN}{20}>32N .
\]
For each $S$ the excluded value $s_0$ contributes at most
$8\cdot4=32$ on the left of~\eqref{eq:ap-total} by
\eqref{eq:ap-indicator}. Deleting these $N$ terms therefore leaves
a positive sum. Some $S$ and $s\in\mathcal K_S\setminus\{s_0\}$
give four solutions of~\eqref{eq:fourroots}. By~\eqref{eq:coset}
we can choose a corresponding $t\notin U(S)$. Reversing the
substitutions in~\eqref{eq:Wdual} and~\eqref{eq:ap-extra} gives
four distinct zeros outside $S$. Together with the eight zeros
prescribed in~\eqref{eq:Lin}, they give the required word
by~\eqref{eq:G}. This proves \propn{prop:attain}.\hfill$\square$

\phantomsection\pdfbookmark[1]{References}{bibliography}
\begingroup
\linespread{1}\selectfont

\endgroup
\end{document}